%% file: main.tex
\documentclass[longauth]{aa}

\usepackage[utf8]{inputenc}
\usepackage{txfonts}

\usepackage{graphicx}
\graphicspath{{Figures/}}

\usepackage{scalerel}
\usepackage[dvipsnames]{xcolor}
\usepackage{booktabs}

\usepackage{siunitx}            
\DeclareSIUnit\angstrom{\protect\text{Å}}

\usepackage{natbib}
\usepackage[nolist]{acronym}    

\usepackage[pdfencoding=auto,psdextra]{hyperref}
\hypersetup{
    colorlinks=true,
    linkcolor=blue,
    filecolor=magenta,
    urlcolor=blue,
    citecolor=blue
}
\makeatletter
\renewcommand*\aa@pageof{, page \thepage{} of \pageref*{LastPage}}
\makeatother

\usepackage[switch, modulo]{lineno} 
\renewcommand{\linenumbers}[0]{}

\usepackage[normalem]{ulem}     

\usepackage{euclid}             

\usepackage{orcidlink}          
\newcommand{\orcid}[1]{\orcidlink{#1}}

\newcommand{\JMASS}{\ensuremath{J_{\sfont{2MASS}}}\xspace}
\newcommand{\HMASS}{\ensuremath{H_{\sfont{2MASS}}}\xspace}
\DeclareMathOperator{\Var}{Var}
\DeclareMathOperator{\rRMS}{rRMS}

\defcitealias{Q1-TP006}{SIR-Q1}
\defcitealias{DR1-TP024}{SIR-DR1-cal}

\begin{document}
\nolinenumbers

\title{Euclid Data Release 1 (DR1)} %
\subtitle{SIR spectroscopic processing and data products}

\maxdeadcycles=500              
\input{authors}                 

%
%
\abstract{%
  Within the \Euclid{} survey mission, spectroscopic data provide
  fundamental input for one of the primary cosmological probes, namely the
  study of large-scale galaxy clustering, while also allowing a
  large range of studies, targeting different objects and different epochs
  in the evolution of the Universe, from stellar populations in our Galaxy to
  distant galaxies and AGNs.  This work provides a summary of the data
  processing steps used to construct the spectroscopic data set
  included in the first public \Euclid{} data release (DR1), together with a
  brief description of the released data products, and of the data quality
  process used to assess the quality level of these products.  
  The Near-Infrared Spectrometer and Photometer (NISP) dispersed images 
  have been processed by dedicated pipelines that automate the processing steps required to go from raw spectroscopic data to a set of fully calibrated one-dimensional spectra.  One `final' spectrum is obtained for each object present 
  in the \Euclid{} photometric catalogue, derived from concurrent imaging
  observations, subject to a magnitude cut excluding all objects with
  apparent \HE-band magnitude fainter than 23.5, i.e. sources yielding
  negligible spectroscopic signal.  The spectroscopic data being released
  include parts of both the Euclid Wide and Deep Surveys (EWS and EDS), with
  the former including observations obtained only with the NISP red
  spectroscopic channel (with passband
  $\RGE \approx \text{\SIrange{1200}{1900}{nm}}$), while the latter includes
  observations obtained with both NISP spectroscopic channels (the blue channel
  having a passband $\BGE \approx \,\text{\SIrange{920}{1370}{nm}}$).  Close to
  161 million red spectra for the EWS, and 7 million red spectra plus
  3.6~million blue spectra for the EDS are part of this release,
  selected to satisfy a quality level that can provide the best
  possible output in terms of redshift measurements for the two surveys.  The
  total number of processed and released spectra, irrespective of any quality
  selection, is instead just above 309 million.  }

%
%
%
%
\titlerunning{The SIR Processing Function}
\authorrunning{Euclid Collaboration: M. Scodeggio et al.}

\maketitle

%
%

\acresetall                     

\section{Introduction}
\label{sec:introduction}

The \Euclid{} satellite spectroscopic data are an integral part of the two main
surveys being carried out as part of the \Euclid{} mission, the so called
\ac{EWS} and \aclu{EDS} \citep[\acs{EDS}, see][]{EuclidSkyOverview, DR1-TP027}.
The main goal for these data is to provide the redshift measurements necessary
to map the large-scale distribution of galaxies, within the galaxy clustering
cosmological probe.  Many other major scientific studies within the domain of
galaxies and AGN formation and evolution studies will also use these
spectroscopic data.  However these non-cosmology studies are not allowed to
place constraints on the definition of the two main surveys, and must therefore
find ways to work around any limitation that might be present in the
spectroscopic data (since many galaxy properties estimation methods require
spectra with a higher \ac{S/N} than what is required for the redshift
measurements).

The spectroscopic observations are carried out with the Near-Infrared
Spectrometer and Photometer \citep[NISP,][]{EuclidSkyNISP, EP-Gillard}.  To
simplify the NISP design, and to reduce the need for moving parts inside the
instrument, it was decided to operate the spectroscopic channel in slitless
spectroscopy mode.  This mode maximizes the spectroscopic multiplexing, since,
in principle, a spectrum is obtained for all the objects within the instrument
\ac{FoV}, without any need to pre-select some sample for spectroscopic
observations, thus avoiding many possible biases that any pre-selection
algorithm might introduce in the resulting spectroscopic sample.  There are
however also negative aspects of slitless spectroscopy that needs to be taken
into consideration.  Firstly, because there are no physical slits to separate
targets, individual spectrograms (a spectrogram is defined as the observed
2-dimensional trace of dispersed light on the detector for a single
astronomical source) overlap each other, requiring sophisticated
de-contamination algorithms to be put in place before the signal from
individual sources can be reliably extracted.  Secondly, the overall diffuse
sky background (primarily zodiacal light) affecting the spectroscopic
observations is much stronger than the typical background for traditional
long-slit multi-object spectrograph observations, introducing a significant
noise component in the resulting spectroscopic data.  Also to be taken into
account, when considering the full range of possible scientific analyses with
slitless spectroscopy data, is the fact that, without the well defined entrance
slits of multi-object spectrographs, some significant self-contamination is
always present in the spectrograms, which causes the spectroscopic \ac{LSF} to
be degenerate with the object spatial extent.

The NISP spectroscopic \aclu{PF} (SIR \acs{PF}) is one of the core components
of the \Euclid Science Ground Segment \citep[as described in][]{DR1-TP033}, and
is responsible for taking as input the raw spectroscopic exposures captured by
the NISP spectrometer, together with auxiliary information about celestial
objects' positions and brightnesses taken from the MER \ac{PF} photometric
catalogue \citep{DR1-TP009}, and to generate scientifically valuable,
decontaminated, wavelength- and flux-calibrated, combined 1-dimensional (1D)
spectra.  These spectra are then passed to the SPE \ac{PF} \citep{DR1-TP025}
for spectral measurements, such as redshift determination and other spectral
feature extractions.

The SIR \ac{PF} processes exposures from the NISP-S instrument, covering both
\ac{EWS} and \ac{EDS} acquisitions, as well as red (`RGS', with passband
$\RGE \approx \text{\SIrange{1200}{1900}{nm}}$ and a resolving power of
$\mathcal{R}>480$) and blue (`BGS', with passband
$\BGE \approx \text{\SIrange{920}{1370}{nm}}$ and a resolving power of
$\mathcal{R}>400$) grisms.  A detailed description of the SIR \ac{PF} was
already provided in the SIR Quick Data Release~1 (Q1) paper \citep[hereafter
\citetalias{Q1-TP006}]{Q1-TP006}, while this paper focuses mainly on the
aspects that are most relevant for \aclu{DR1} \citep[\acs{DR1},][]{DR1cite,
  DR1-TP001}, both in terms of the new features introduced in the pipeline, and
of the spectroscopic data included in the release.  All important spectroscopic
calibration details are instead provided in the dedicated paper
\citet[hereafter \citetalias{DR1-TP024}]{DR1-TP024}.

\section{Scientific pipelines}
\label{sec:pipelines}

The SIR \ac{PF} has been designed to handle spectroscopic exposures using both
NISP-S grisms; switching between them requires only a change in the pipeline
configuration, and in the corresponding grism-specific calibration files.  For
the \ac{EWS} each pointing consists of four dithered exposures, ensuring
continuous sky coverage despite the physical gaps present in the VIS and NISP
detector arrays.  The red-grism observations utilize two different gratings
(RGS000 and RGS180\footnote{The third red grism present in the NISP instrument,
  RGS270, has been invalidated and is not used in flight
  \citep[see][]{EP-Gillard}.}) at four distinct orientations, defined by
Grism-Wheel Assembly (GWA) tilts ($\ang{0}, \pm\ang{4}$), following a specific
'K' dithering sequence: RGS000+0 → RGS180+4 → RGS000-4 → RGS180+0. In contrast,
blue-grism observations (BGS000) are always acquired at the nominal position
(GWA tilt $\ang{0}$).  Consequently, the pipeline operates using exactly five
distinct configurations and the corresponding calibration file sets.

Because of the gaps in the NISP detector array, not all the objects that are
present in the \ac{FoV} for a given survey pointing produce four recorded
spectra on the detectors: this happens only for just under 50\% of the objects,
while another comparable fraction yields three recorded spectra, and fewer than
5\% of the objects produce only one or two spectra.  Moreover, because of the
small spatial overlap between adjacent pointings, objects in these overlap
regions end up with more than the canonical four recorded spectra (potentially
up to 16 spectra, for objects in corner areas where four different pointings
overlap).  However, individual spectra might be missing some fraction of the
nominal wavelength coverage due to the gaps, as well as some individual pixels
due to poor-signal quality flagging (Sect.~\ref{sec:spectra-extraction}).
Therefore the final spectrum produced by the pipeline for a given object
(Sect.~\ref{sec:spectra-combination}) might be the result of the combination of
a variable number of individual spectra, with this number changing multiple
times along the full spectrum's wavelength range.

From the software architecture point of view, the SIR \ac{PF} is composed of a
number of distinct `\aclp{PE}' (\acsp{PE}\acused{PE}), with the high-level
functionalities encoded via Python scripts and functions, and the low-level
data I/O functions written in C\texttt{++} to maximise efficiency.  After a
brief outline of the SIR \ac{PF} input data in Sect.~\ref{sec:input-data},
the remainder of this section presents a description of these various~\acp{PE}.

\subsection{Input data}
\label{sec:input-data}

The two main inputs for the SIR \ac{PF} are a set of four raw NISP-S exposures
(\path{DpdNispRawFrame}) that make up one \ac{ROS} of the spectroscopic
\ac{EWS} pointing, and a set of photometric catalogues produced by the MER
\ac{PF} (\path{DpdMerFinalCatalog}), which cover an area of the sky that
overlaps with the one covered by the four NISP-S exposures. Each exposure
consists of the spectroscopic signal, the associated 8-bit quality factor
computed on-board \citep[following][]{2016PASP..128j4504K} and the exposure
meta-data.  Other input data for the SIR \ac{PF} include the
astrometrically-registered, background-subtracted, and flux-calibrated image
cutouts of individual sources, with the associated variance and segmentation
maps produced by the MER \ac{PF}, relevant for the spectrogram de-contamination
and spectral extraction steps.  Additional inputs are the NISP illumination
history \citep{DR1-TP038}, relevant for the masking of persistence signals
originating from previous NISP exposures, and the set of SIR calibrations,
briefly mentioned in Sect.~\ref{sec:calib-pips} \citepalias[and described in
full detail in][]{DR1-TP024}.

Since it is totally impractical to carry out object detection on the
spectroscopic exposures (because of the widespread overlap among the signals
from neighbouring sources), it was decided that the SIR \ac{PF} view of the sky
would be entirely dependent on the MER photometric catalogue.  Because of this,
whenever an object is missing from that catalogue (for a variety of possible
reasons, but primarily due to possible de-blending failures), no effort is made
to extract a spectroscopic signal, or to account for that signal in the
decontamination of neighbouring objects signals, inside the SIR \ac{PF}.  Since
the MER catalogue is not limited at a fixed signal or \ac{S/N} at the faint end
of the signal distribution, while the very faint sources do not contribute any
significant signal in the spectroscopic exposures, the SIR \ac{PF} imposes its
own fixed magnitude cut at
$\HE = -2.5\logten(\mathtt{FLUX\_H\_TEMPLFIT}) + 23.9 < 23.5$\footnote{Notice
  that this limiting magnitude was set to a shallower $\HE \leq 22.5$ for the
  previous \Euclid release Q1 \citep[see][]{Q1-TP006}.} on the input catalogue,
and ignores completely the presence of fainter objects at all stages of the
data processing.  This choice of a limiting magnitude results in only 32\% and 
19\% of all sources in the MER \ac{EWS} and \ac{EDS} catalogue, respectively, 
being considered as spectroscopic targets.  At the bright end of the magnitude 
distribution, the MER catalogue flux estimates are not reliable, due to the 
saturation of these sources in the NISP-P images, and therefore for bright sources 
with $\HE \leq 16.0$ the SIR \ac{PF} replaces the NISP-P based magnitudes with the
equivalent ones extracted from the Two Micron All Sky Survey catalogue
\citep[2MASS,][]{2006AJ....131.1163S} whenever magnitude estimates are needed
at specific stages of the pipeline (selection of bright stars for pointing
adjustment and geometric calibrations, zeroth-order masking, decontamination,
data quality evaluation).  One further selection criterion applied to the
objects list in the MER photometric catalogue is based on a combination of
parameters that quantifies the likelihood of an object to be a spurious
detection: only the objects with the parameters $\mathtt{SPURIOUS\_FLAG} = 0$
and $\mathtt{ELLIPTICITY} < 0.85$ are taken into consideration by the SIR
\ac{PF} (this selection results in a cut of $\sim 26\%$ of the objects in the
MER catalogue, both for \ac{EWS} and \ac{EDS}, with the ellipticity cut meant
to exclude detections with unrealistically high isophotal axial ratio that
might nonetheless survive the spurious flag selection).

\subsection{Pre-processing}
\label{sec:pre-processing}

The first steps in the data processing chain are related to the removal of
detector-induced artefacts.  Since the same NISP detectors are involved with
both imaging and the spectroscopic observations, even though with different
electronic read-out modes, this part of the pipeline is developed in common
with the NIR \ac{PF}, and is detailed in \cite{DR1-TP003}.  The main actions
taking place in these pre-processing steps include: bad pixel masking (the
identification of known pixels systematically producing unusable or suspicious
signal); linearity correction (the correction for the nonlinear detector pixel
behaviour; saturation flagging, and conversion of signal from ADU to
electrons); persistence masking (see below); dark subtraction (the subtraction
of the thermal contribution from the detected signal); cosmic ray rejection
(the masking of pixels with an excessive \ac{QF} $\geq 50$ corresponding to
significant residuals in the onboard up-the-ramp fit); a re-mapping of the NISP
data-frames (a SIR-specific interpolation-free rotation of the frames onto the
SIR coordinate system to align the dispersion axis mostly horizontally and to
have the same dispersion direction on all frames); the creation of the
SIR-specific data quality bit-mask.  Within this mask both `permanent bad'
pixels (i.e., those whose response to incoming illumination is always
significantly different from the average pixel response within one of the NISP
detectors), and `transient bad' pixels (i.e., those whose response is only
temporarily altered, such as in the case of cosmic ray hits, or in the presence
of persistence signal) are considered (details on how these categories are
defined are available in \cite{Q1-TP003}).  The list of possible bad pixel
flags used for these data is presented in Table~\ref{tab:sci-bitmask}.

\begin{table}
  \caption{Description of the bits used in the preprocessed
    \texttt{DpdSirScienceFrame}s.  Labels in italic are considered only
    warnings, and the related pixels are not excluded from the data processing
    steps.}
  \label{tab:sci-bitmask}
  \centering
  \begin{tabular}{clp{0.55\linewidth}}
    \toprule
    Bit & Label           & Description                      \\
    \midrule
    0   & \path{INVALID}      & Summary flag for invalid pixel \\
    1   & \path{NIR_INVALID}  & Invalid from pre-processing steps   \\
    5   & \textit{\path{LOWQE}}    & Low \acl{QE}   \\
    8   & \path{ZERO}         & Contaminated by 0-th order signal \\
    9   & \textit{\path{MISSING}}  & All neighbouring pixels invalid\\
    10  & \path{SATUR}        & Saturated  \\
    11  & \textit{\path{SIGCONT}}  & Contaminated from nearby source \\
    12  & \path{VOID}         & Outside of area used for extraction \\
    13  & \path{PERSIST}      & Affected by persistence \\
    14  & \textit{\path{PERMODFAIL}} & Failed persistence calibration \\
    15  & \textit{\path{DARKNODET}}  & Dark current not detected in calibrations \\
    18  & \path{GHOST}        & Contaminated by ghost \\
    19  & \path{SCATTER}      & Contaminated by scattered light \\
    20  & \path{MOVING}       & Moving object detected \\
    21  & \path{TRANS}        & Transient object detected \\
    \bottomrule
  \end{tabular}
\end{table}

\begin{figure*}
  \sidecaption
  \includegraphics[width=12cm]{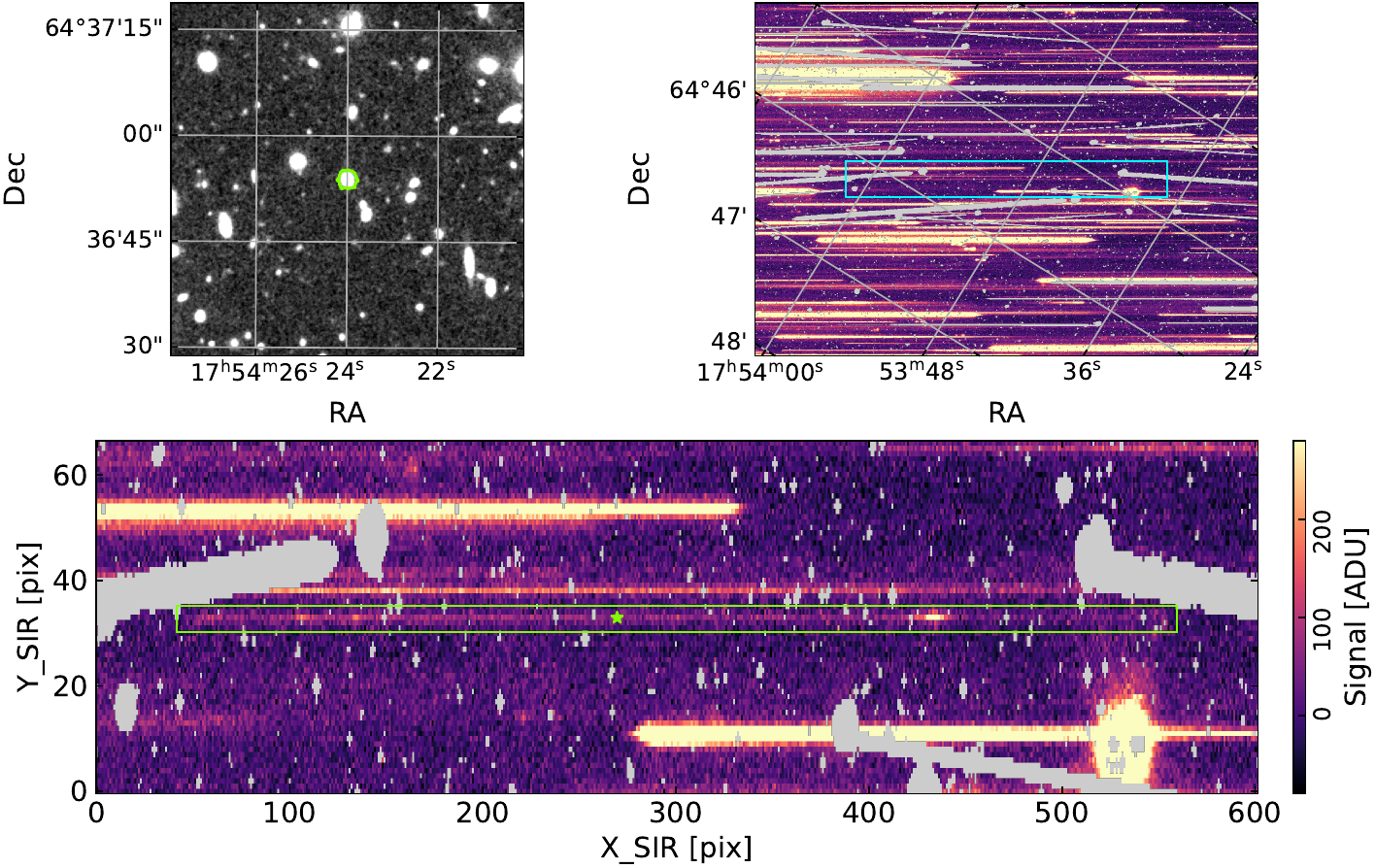}
  \caption{Illustration of the various exposures entering the SIR pipeline for
    object ID 2684805791647806429, a $\JE = 20.5$ galaxy at redshift $z = 1.63$
    (same as in \citetalias{Q1-TP006}).  \emph{Upper left}: \ang{;;50}-cutout
    from the MER \JE-band deep-stack, centred on the object (green contour).
    \emph{Upper right}: Close-up on detector \#42 of the preprocessed
    persistence-masked background-subtracted RGS000\texttt{+}0 spectroscopic
    exposure (pointing ID \num{11953}) around the spectrogram of the same
    object (blue box); the original pixels flagged as unusable (bad pixels,
    cosmic rays, persistence, etc.) are in grey.  \emph{Bottom}: Zoom-in of the
    blue box in SIR coordinates.  The effective extraction window is indicated
    as a green box, the position of the reference wavelength is marked with a
    star.}
  \label{fig:J+RGS000}
\end{figure*}

The persistence masking step (e.g. Fig.~\ref{fig:J+RGS000}) is a significant
improvement in the \ac{DR1} processing, and is designed to properly identify
and mask all the pixels in a given SIR exposure that are affected by
persistence signals, as described in \cite{DR1-TP038}.  The identification of
persistence-affected pixels is carried out on the basis of the previous 5 hours
of illumination history of the NISP detectors, including both photometric and
spectrometric acquisitions.  The pixels predicted to have a persistence signal
in excess of \SI{30}{e^{-}} are flagged in the SIR data quality bit-mask.  This
value was chosen as a compromise between effective persistence masking (which
would favour a lower flagging threshold) and extensive signal loss in the
extracted spectra (which would favour a higher threshold), based upon feedback
from the quality of redshift measurement results.

\subsection{Spectral location}
\label{sec:spectra-location}

Starting from the (RA, Dec) sky position of the objects included in the MER
photometric catalogue, the first stage of the SIR \ac{PF} is tasked with locating,
with sub-pixel accuracy, the spectral traces of those objects on the NISP
detectors.  Three main steps are involved in this task: the \Euclid telescope
pointing registration, the so-called Spectra Location, and the removal of any
residual tilt between the actual spectral traces and the model traces defined
during the spectra location step.

The pointing registration is the mandatory first step, made necessary by the
fact that, for each survey pointing, the commanded telescope pointing
coordinates, registered in the raw NISP-S data frames, can differ from the
effective ones during the NISP-S exposure by up to \ang{;;7} (this is related
to the satellite guiding system characteristics).  To satisfy the mission
wavelength calibration requirements it is necessary to locate the position of
each object from the photometric catalogue with an accuracy of less than
0.4~NISP pixels (or \ang{;;0.12}), and therefore we need to greatly reduce the
effective uncertainty on the telescope pointing.  This reduction is
accomplished by locating on the NISP-S raw data the zeroth-order spectra from
bright stars in the \ac{FoV}, and by computing the differences between their
measured positions and the predicted ones on the basis of the objects' sky
coordinates, the nominal telescope pointing, and the detector layout on the
\ac{FP}.  This is carried out only over the central four NISP detectors, which
are close to the optical axis, where optical distortions affecting the shape of
the zeroth-order spectra are at their minimum.  A roto-translation is computed
on the basis of the differences, and used to obtain a very accurate estimate of
the effective telescope pointing for each NISP-S exposure (residual pointing
offsets from single zeroth-order spectrum measurements are of the order of
0.1~pixels).

The second step in the task is the proper spectral location one, where three
separate geometric calibration models \citepalias[see][]{DR1-TP024} are used to
predict the detailed layout of the 2D~spectrogram for each object in the
magnitude-limited portion of the MER photometric catalogue that the SIR \ac{PF}
takes into consideration.  This layout is computed by combining information
from three models. The first one is the `astrometric model' (the so-called OPT
model, including detailed metrology of the \ac{FP}), which provides a mapping
from sky coordinates (RA, Dec) to the first-order detector position
$(x_{\text{r}}, y_{\text{r}})$ at reference wavelength $\lambda_{\text{r}}$
(using the same notation as in \citetalias{DR1-TP024}). Secondly, there is the
`curvature model' (the so-called CRV model), which provides a mapping for the
cross-dispersion position of incident light along the spectral trace for any
wavelength and dispersion order (limited to zeroth and first orders for this
data release). Finally, there is also the `inverse dispersion solution' (the
so-called IDS model), which provides a mapping between incident wavelength
$\lambda$ and position along the spectral trace.

The third and final step in the task is needed to remove some possible
misalignment between the actual spectral traces and the predicted ones on the
basis of the curvature model.  This misalignment is believed to be due to some
small jitter in the NISP \ac{GWA} positioning, resulting in a small uncertainty
associated with the effective grism position angle, and therefore to the
effective dispersion direction during each NISP-S exposure.  Since a full
calibration for this effect is not yet available, an empirical correction to
the traces predicted by the curvature model is estimated, on a per-detector
basis. The estimate is obtained by computing the mean differences between the
peak of the actual trace for bright stars and the corresponding predicted one
at different positions (seven positions for the RGS data, and five for the BGS
ones) along the trace itself, then averaging these differences over the set of
bright stars visible in the exposure, and fitting the values of these
differences with a straight line as a function of position along the trace.

The detailed information about the on-detector location of the spectral trace
for each object being handled by the SIR \ac{PF} is stored in the so-called SIR
`Location Table', for both the first- and the zeroth-order spectrograms.  These
tables are only used internally within the SIR \ac{PF}, and for this reason
they are not part of the \ac{DR1}.

\subsection{Detector scaling and background subtraction}
\label{sec:qe_background}

As detailed in \citetalias{Q1-TP006}, the detector scaling and the background
subtraction steps play a significant role in making sure all spectrograms from
separate individual spectroscopic exposures are consistently handled,
irrespective of the shifts in the NISP \ac{FP} position (and therefore of the
spectrogram location on the NISP detectors) introduced by the telescope
dithering between individual exposures.
The detector scaling corrects for response variations within a detector, and
across detectors, due to differences in the effective \ac{QE} of individual pixels
inside each detector. To eliminate these response variations, the spectroscopic image
is divided by a `master flat', derived separately for each detector.  For \ac{DR1},
this master flat is taken to be achromatic, and is computed assuming a uniform
illumination of the \ac{FP} by the zodiacal background.

The purpose of the background-subtraction step is to estimate and subtract from
the dispersed images the additional flux component not directly associated with
individual sources, but originating instead from the zodiacal diffuse
background, scattered and stray-light (diffusion), and ghosts (reflections).
Since no detailed ghost and stray-light models for the spectroscopic channel
are available for \ac{DR1}, it was decided to compute and subtract from the
data a uniform background, computed separately for each spectroscopic exposure
and each NISP detector.  This background level is obtained from an estimation
of the mode of the distribution of the background intensity from valid
`background-dominated' pixels, i.e. pixels not covered by zeroth- and
first-order spectrograms of sources, as well as not being masked as invalid
during pre-processing.  Depending on the detector, grism mode, and telescope
pointing, 5 to 20\% of all pixels in each detector are identified as valid, and
can be used for the mode estimation.

\subsection{Spectral decontamination}
\label{sec:spectra-decont}

Dispersed images, like those obtained with \Euclid NISP-S, suffer from
cross-contamination, i.e., the spectrogram of each source is potentially
contaminated by flux from other sources in close proximity (this includes
zeroth- and first-order contamination and possibly higher-order contamination
from very bright sources).  The observation in four different dispersion
directions mitigates the impact of contamination to a certain extent.  However,
at the sensitivity of \Euclid, we expect a large number of potentially
contaminating sources (10 to 30 contaminants per source of interest in
non-crowded fields, see \citetalias{Q1-TP006}).  This makes the accurate
decontamination a mandatory step in the processing of \Euclid's spectroscopic
data. The decontamination steps have been described in \citetalias{Q1-TP006},
and here we only present a brief summary of the procedure.

Contamination from zeroth-order spectrograms is simply masked out, without any
attempt at subtracting it.  The Location Table is used to identify and locate
zeroth-order spectrograms for sources bright enough to produce significant
contamination (for the \ac{DR1} processing, this limit is set to
$\JE \leq 20.0$).  The zeroth-order spectrum is then masked by a rectangle, with
extensions empirically determined from the object's magnitude: minimum and
maximum sizes for the spatial and dispersion directions are set to
\SIrange{14}{29} and \SIrange{29}{55}{pixels}, respectively.  Note that an
improved masking of the zeroth orders (including diffraction spikes for the
brightest ones) will be implemented in later versions of the pipeline.

Contamination from first-order spectrograms is subtracted out on the basis of a
model of each contaminant spectrogram.  First, for each source to be
decontaminated, the location table is used to identify possible contaminants,
taking into consideration only objects with $\HE \leq 20.5$ and at most
2.5~magnitudes fainter than the source of interest; this selection allows for
the identification of contaminants with a significant spectral continuum and an
overall intensity above approximately 10\% of the intensity of the spectrogram
to be decontaminated.  In the second step, the intrinsic (1D) continuum
spectrum of the contaminants is modelled using two methods: for bright
contaminants (i.e. detectable spectral continuum within 10\% of broad-band
NISP-P photometry fluxes, which involves only a few percents of sources), a
power-law is fit to the spectrogram continuum; for fainter contaminants,
instead, a power-law continuum is estimated from NISP-P \YE, \JE, and \HE
photometry or, if missing (e.g. because of saturation), the 2MASS \JMASS and
\HMASS flux densities.  In both cases, emission lines detected at a $5\sigma$
level are accounted for (i.e. first masked in the continuum estimate, and then
added back on the spectrum estimate).  Subsequently, the spectrum is spatially
distributed over the NISP-P continuum source spatial profile (as measured from
the \JE image) to obtain a model of the (2D) spectrogram.  For sources that are
saturated, the procedure always assumes a point-source profile.  Finally, this
2D~spectrogram model of each contaminant is subtracted from the spectrogram to
be decontaminated.  We note that individual zeroth-order masked and first-order
decontaminated spectrograms are just intermediate products within the SIR
\ac{PF}, and as such are not part of the \ac{DR1} release.

\subsection{Spectral extraction}
\label{sec:spectra-extraction}

The extraction of (1D) spectra from the slitless (2D) spectrograms follows a
maximum-likelihood `optimal extraction' scheme \citep{robertson_optimal_1986,
  horne_optimal_1986}, replacing the simple averaged summation adopted in the
Q1 processing.  Prior to extraction, the single-dither spectrograms are
resampled along the dispersion direction onto a regular wavelength grid
comprising 531~pixels, with a sampling of \SI{1.34}{nm.pixel^{-1}} for the RGS
configurations, and 433~pixels with \SI{1.23}{nm.pixel^{-1}} for the BGS
configuration \citep{EP-Gillard}. Each spectrogram is simultaneously resampled
for trace inclination and curvature, as well as for virtual slit, with a
cross-dispersion spatial sampling of \ang{;;0.3}\,\si{px^{-1}} \citepalias[for
all details, see][]{Q1-TP006}.

\begin{figure*}
  \centering
  \includegraphics[width=0.8\linewidth]{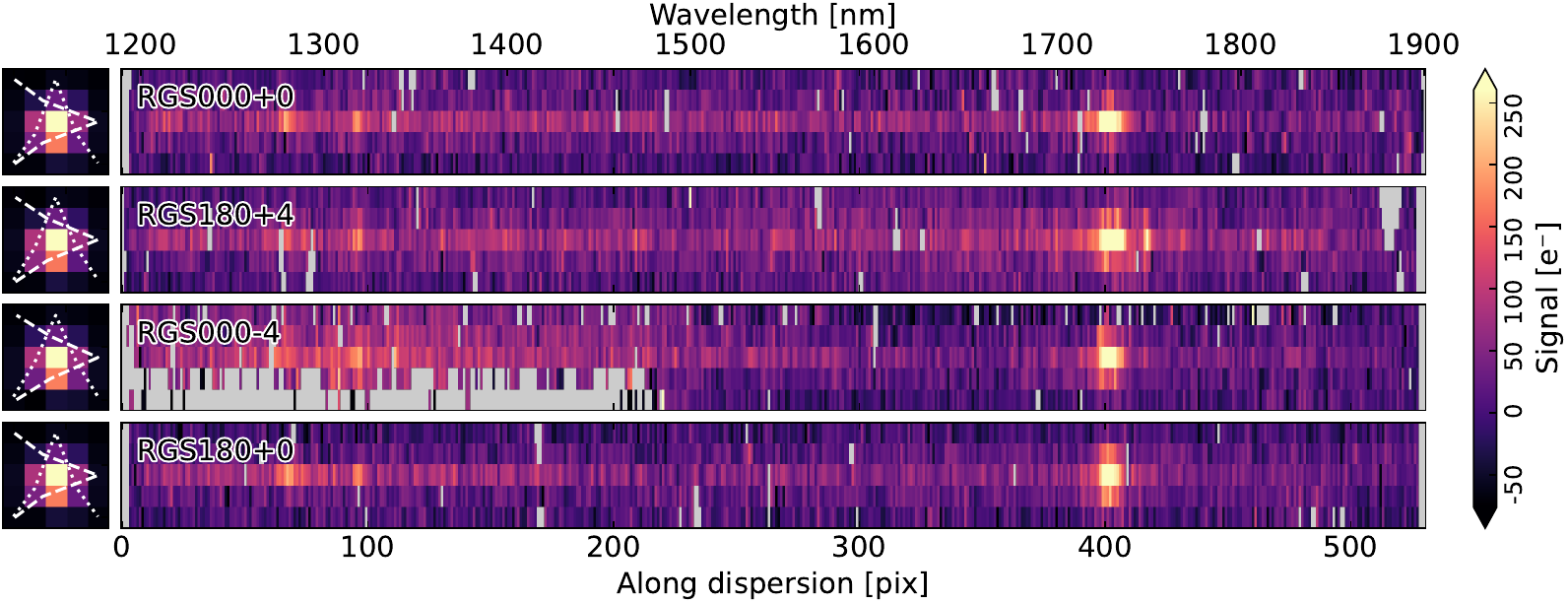}
  \caption{Four $5 \times 531$~pixel (corresponding to
    $\ang{;;1.5} \times \SI{711.54}{nm}$) decontaminated and resampled
    spectrograms for object ID 2684805791647806429 (DR1, $z = 1.63$) and grisms
    RGS000\texttt{+}0, RGS180\texttt{+}4, RGS000\texttt{-}4, and
    RGS180\texttt{+}0 (from top to bottom). 
    Resampled pixels flagged as unusable (\protect\path{NOT_USE}) are in grey.
    \emph{Left}: corresponding effective \JE-band photometric cutouts, from
    which are estimated the cross-dispersion profiles (dashes) and \acp{LSF}
    (dots).}
  \label{fig:xtract-rgs}
\end{figure*}

At each wavelength bin~$i$, the spectrum is estimated by a linear fit of the
amplitude of a flux-normalised cross-dispersion profile $\hat{P}$ to the pixel
data ($s_{ij} \pm \sigma_{ij}$) within the extraction window.  The optimal
estimators for extracted signal and associated variance are given by
\begin{equation}
  \label{eq:optext}
  \begin{aligned}
    S_{i}       & = \frac{\sum_{j} w_{ij} s_{ij}}{\sum_{j} w_{ij} \hat{P}_{j}}
    \quad\text{with}\quad w_{ij} = \hat{P}_{j}/\sigma_{ij}^{2}\;, \\
    \quad\text{and}\quad \Var(S_{i}) & = \frac{1}{\sum_{j} w_{ij} \hat{P}_{j}}\;.
  \end{aligned}
\end{equation}
Here the summation extends over the cross-dispersion direction of the
resampled spectrogram, limited to the extraction window (typically 5 pixels
wide, see Fig.~\ref{fig:xtract-rgs}).

A key feature of the SIR optimal extraction implementation for slitless
spectroscopy is that the cross-dispersion profile $\hat{P}$ is not estimated
directly from the spectrogram (which is too noisy for the majority of sources,
and might also suffer from the presence of cross-contamination residuals),
but instead derived from the corresponding imaging thumbnail produced from the
MER \JE-band stack.  The segmented cutout, originally sampled at
\ang{;;0.1}\,\si{pixel^{-1}}, is convolved with a 2D~Gaussian to match the mean
NISP-S \ac{PSF}, rotated and sheared consistently with the spectrogram
resampling geometry, and rebinned to the \ang{;;0.3}\,\si{pixel^{-1}} spatial
sampling of the dispersed images \citepalias[see details in][]{Q1-TP006}.  The
resulting dither-specific photometric cutout provides both an estimate of the
effective single-dither \ac{LSF} (when marginalised over the
cross-dispersion direction) and the cross-dispersion profile $P$ (when
marginalised over the dispersion direction), both of which combine the
instrumental \ac{PSF} with the intrinsic spatial extents of the source
(Fig.~\ref{fig:xtract-rgs}).

The cross-dispersion profile $P$ is subsequently normalised to define the
extraction profile $\hat{P}$.  To account for aperture corrections
(i.e. corrections for the fraction of flux falling outside the extraction
aperture), $P$ is not normalised in flux over the restricted extraction window
used in Eq.~(\ref{eq:optext}), but over the generally larger extent of the
uncropped photometric cutout, which should include a large fraction
(in most cases more than 95\%) of the source flux.

\begin{figure*}
  \centering
  \includegraphics[width=0.8\linewidth]{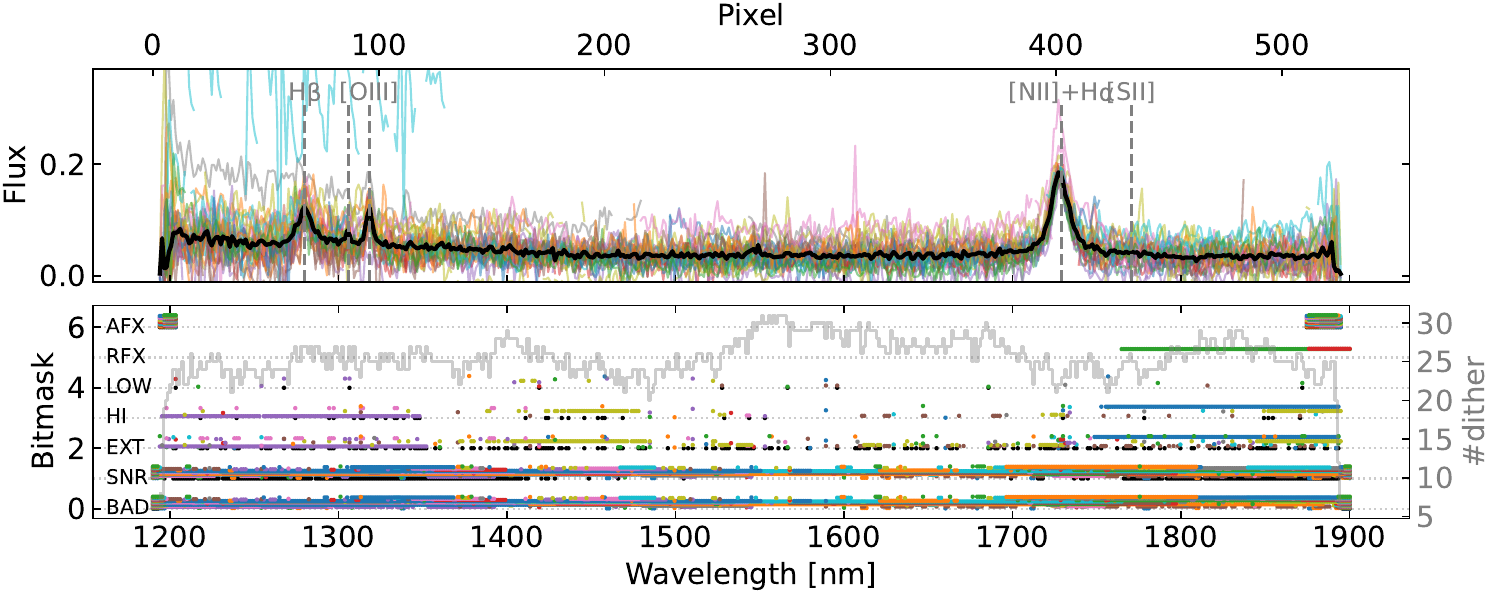}
  \caption{\emph{Top}: RGS single-dither extracted spectra for object ID
    2684805791647806429 (coloured) as well as the deep-combined spectrum
    (black).  Fluxes are in units of \SI{e-16}{erg.cm^{-2}.s^{-1}.\AA^{-1}}.
    Notable emission lines at redshift $z = 1.63$ are highlighted by dashed
    vertical lines.  \emph{Bottom}: Individual bit flags (see
    Table~\ref{tab:bitmask}) for all pixels of the single-dither spectra
    (coloured) and combined spectrum (black) and the effective number of
    separate exposures that entered the combination (grey).}
  \label{fig:combspec-rgs}
\end{figure*}

Because pixels in the extracted (and combined) 1D spectra cannot be placed in a
direct, one-to-one correspondence with the original NISP-S detector pixels, a
different set of flags, with respect to those used for the 2D dispersed frames,
is used to identify pixels containing potentially low-quality signal in these
data products.  The list of these flags is presented in
Table~\ref{tab:bitmask}.  While a more detailed discussion of these flags is
presented in \cite{Q1-TP006}, here we provide only a brief summary of their
meaning:
\begin{description}
\item[\path{NOT_USE},] if the fraction $\sum_{j} \hat{P}_{j}$ of the normalised
  profile within the extraction window (excluding masked pixel of infinite
  variance) is less than 50\%, \emph{or} if $\zeta > 5$, where $\zeta$ is the
  $z$-score (statistical significance) of the final $\chi^{2}$ (i.e. the
  observed spatial profile is inconsistent with expected profile up to the flux
  errors), \emph{or} if any (unmasked) pixel is more than $10\sigma$ from
  profile expectations;
\item[\path{LOW_SNR},] if $\sum_{j} \hat{P}_{j} < 70\%$;
\item[\path{EXT_PBR},] if $\zeta > 3$ (the observed profile is only marginally
  compatible with assumed profile and flux errors);
\item[\path{HIGH} or \path{LOW},] if any pixel of the observed profile is more
  than three~$\sigma$ above or below expectations.
\end{description}
Figure~\ref{fig:combspec-rgs} shows examples of optimally-extracted spectra
(after relative and absolute flux calibrations) along with their bit-masks.

\begin{table}
  \caption{Description of the bit used in the resampled spectrogram,
    single-dither extracted spectrum and combined spectrum bit-mask; all bits
    except \protect\path{NOT_USE} are warnings of suspicious behaviour.}
  \label{tab:bitmask}
  \centering
  \begin{tabular}{cll}
    \toprule
    Bit & Label           & Description \\
    \midrule
    0   & \path{NOT_USE}  & Invalid \\
    1   & \path{LOW_SNR}  & Low \acl{S/N} \\
    2   & \path{EXT_PBR}  & Suspicious extraction/combination \\
    3   & \path{HIGH}     & Suspected high \\
    4   & \path{LOW}      & Suspected low  \\
    5   & \path{REL_FLUX} & Suspicious relative flux scaling \\
    6   & \path{ABS_FLUX} & Suspicious absolute flux scaling \\
    \bottomrule
  \end{tabular}
\end{table}

Since it is a maximum-likelihood estimator, optimal extraction maximises the
\ac{S/N} under a Gaussian-noise assumption, while down-weighting the influence
of pixels with large uncertainties or poor agreement with the expected spatial
profile~$P$ (e.g. decontamination residuals or unmasked zeroth-order signal),
and allowing for built-in aperture corrections.  These benefits come at the
cost of model dependencies, particularly with respect to profile centring
\citepalias[directly related to the precision of the optical models of the
spectrogram traces, see][]{DR1-TP024} and morphology (from the \ac{PSF} model
for point sources, or MER-segmented \JE-band cutout for extended sources).
These limitations are most evident for point or undersampled
sources\footnote{As noted in \citetalias{DR1-TP024}, the cross-dispersion
  profile is under-sampled for point sources
  ($\text{FWHM} \approx \SI{1.4}{px}$), but becomes reasonably sampled for
  \ang{;;0.5} distant galaxies.}, where 2D-resampling artefacts can produce
low-level spectral oscillations (`wiggles'), especially for tilted
spectrograms.  These oscillations originate from small changes in the effective
cross-dispersion profile along the resampled spectrogram, taking place when the
peak of the tilted spectral trace goes from being centred on a single pixel at
a certain wavelength to being equally partitioned between two adjacent pixels
at a different wavelength.  Additional limitations for the optimal extraction
arise from the assumption of an achromatic spatial profile, although this
effect is expected to be subdominant compared with the resampling-induced
systematics.  These limitations, mostly impacting the flux measurements of
point sources, at the level of less than 5\%, are being investigated for future
data releases.

\subsection{Flux scaling}
\label{sec:flux-scaling}

The extracted 1D spectra need to be transformed from instrumental units into
physical units before any spectral feature measurement is made.  This
transformation is carried out in two separate steps, to take into account
different instrumental properties.

Large-scale transmission variations in the NISP instrument must be
measured and corrected to ensure consistent flux measurements for sources.  To
accomplish this, a relative flux scaling solution (RFX) is derived, separately
for each grism-tilt configuration, using repeated observations of bright stars
in the self-cal field.  The special dithering pattern used for these
observations has been designed to make sure a given bright star is observed at
different positions in the NISP \ac{FP}, to facilitate the mapping of these
transmission variations.  The RFX is applied to the extracted spectra
based on the grism-tilt configuration and the location of the spectrum in the
\ac{FP}.  This correction ensures that a consistent instrumental flux (prior to
absolute scaling) is reported for a given source, irrespective of the
observational details.  For the \ac{DR1} data processing, the RFX has been
assumed to be achromatic and stationary (for more detail see the
discussion in \citetalias{DR1-TP024}).

After the RFX has been applied and the corresponding quality bit
\path{REL_FLUX} propagated, each extracted spectrum is divided by a
grism-tilt-specific sensitivity function produced by a specialised calibration
pipeline, starting from dedicated observations of reference DA2.4 white dwarf
star GRW+70\,5824 \citep{2011ApJ...743..138G}.  This converts the instrumental
flux units into physical units chosen to be
\si{erg.cm^{-2}.s^{-1}.\angstrom^{-1}}.  In this way, each individual spectrum
is flux calibrated in an absolute sense, making them intrinsically comparable.
The \path{NOT_USE} and \path{ABS_FLUX} flags associated with the sensitivity
product are carried forward in the spectrum bit-mask.

\subsection{Spectral combination}
\label{sec:spectra-combination}

Independent realisations of a source's intrinsic spectrum, obtained from
different observations -- within an \ac{EWS} \ac{ROS}, or more generally for
\ac{EDS} -- are merged by the `spectra combination' \ac{PE}.  For each source
within a MER tile, the \ac{PE} gathers and combines all the available extracted
and calibrated spectra, yielding a flux-calibrated spectrum robust against both
statistical and systematic uncertainties.

Residual defects in individual spectra -- decontamination residuals, unmasked
bad pixels, bright zeroth-order spikes, ghosts, etc. -- make a simple mean
insufficiently robust for the combination, as the observed dispersion between
observations may not be compatible with the quoted variance because of
untracked systematic errors.  Alternatively, the small number of inputs --
typically $N \approx 4$ dithers per \ac{ROS} in the \ac{EWS} -- makes a simple
median statistically inefficient.  A pixel-level outlier rejection, similar to
Grubbs' test \citep{Grubbs1969} but based on the `pull'~$p$ rather than the
$z$-score $\zeta$, is therefore applied before the combination is computed
\citepalias[see][for details]{Q1-TP006}.  Given the better control of
systematics in \ac{DR1} (notably thanks to the optimal extraction, see
Sect.~\ref{sec:spectra-extraction}), it was decided to be stricter on the
pull-clipping than for Q1~production, and therefore for \ac{DR1} single-dither
pixels with pull value $|p| > 3$ are iteratively masked.  The $n \leq N$
surviving values that are supposedly statistically consistent are then combined
by inverse-variance weighted averaging, giving the combined flux and its
variance.  The following bit-mask values are set to monitor this process
(Table~\ref{tab:bitmask}):
\begin{description}
\item[\path{NOT_USE},] if $n < 2$, \emph{or} $n/N < 50\%$, \emph{or} the
  $z$-score of the final combination is $\zeta > 5$ (i.e. selected samples are
  still inconsistent with quoted errors and estimated intrinsic dispersion);
\item[\path{LOW_SNR},] if $n/N < 70\%$;
\item[\path{EXT_PBR},] if $\zeta > 3$ (samples barely compatible with errors
  and intrinsic dispersion);
\item[\path{HIGH} or \path{LOW},] if any pull of retained pixels shows
  $p_{i} > +3$ or $p_{i} < -3$, respectively.
\end{description}

The standard deviation of the effective \ac{LSF} of the combined spectrum is
the \ac{RMS} of the standard deviations of the input single-dither \acsp{LSF}
(Sect.~\ref{sec:spectra-extraction}).  Figure~\ref{fig:combspec-rgs} shows
examples of single-dither and combined spectra after relative and absolute flux
calibration, as well as the number of selected samples during the combination.

\section{Calibration pipelines}
\label{sec:calib-pips}

All the calibration data needed to run the SIR \ac{PF} are obtained using a set
of dedicated calibration pipelines, which are described in detail in the
companion SIR \ac{DR1} calibration paper \citepalias{DR1-TP024}.  Here we only
present a very short summary of these pipelines, organised around the data
products where the calibration data are stored.

\subsection{Geometric calibrations}

\paragraph{Focal Plane Assembly calibration.} 
This model describes the physical arrangement and misalignments of the
16~detectors of the NISP, providing the linear transformations from \ac{FP}
coordinates (in~mm) to detector coordinates (in~pixel).  Since ground-based
metrology did not fully reproduce the in-flight configuration, an effective
model was calibrated from in-flight astronomical sources by optimising detector
positional offsets within the \ac{WCS} framework.  For \ac{DR1}, the resulting
calibration was integrated into the optical model (described below), rather
than being provided as a standalone product.

\paragraph{Optical calibration (OPT).} 
Along with the aforementioned detector metrology, the optical model
(\texttt{DpdSirOptModel}) is the astrometric solution providing a continuous
mapping from celestial coordinates to the reference focal-plane position
$(x_{\text{r}},y_{\text{r}})$ of a spectrogram at a defined reference
wavelength~$\lambda_{\text{r}}$, that is the \ion{Mg}{I} line at \SI{1504}{nm}
for the RGS and the Pa\,$\beta$ feature at \SI{1282}{nm} for the BGS.  For DR1,
this procedure models the first- and zeroth-order spectrograms (other
dispersion orders, notably $-1$ and $+2$, are not considered), using a linear
sky-to-focal-plane transformation refined by fifth-order 2D~polynomials to
account for optical distortions.  The calibration uses bright (yet unsaturated)
stars observed in the self-cal field across multiple frames and grism-tilt
configurations.  It proceeds in three stages: pointing registration,
zeroth-order calibration, and first-order calibration.  Zeroth-order positions
are used to determine and iteratively refine the effective pointing and
polynomial model.  First-order reference spectral features are localised
independently along the dispersion and cross-dispersion directions using
Gaussian fits to collapsed spectral profiles; measurements failing quality
criteria are rejected, and the final polynomial coefficients are obtained
through $\chi^2$ minimisation using a few thousand sources over the~\ac{FP}.

\paragraph{Curvature calibration (CRV).} 
The curvature model (\texttt{DpdSirCrvModel}) characterises the spatial
curvature of first-order spectrogram traces relative to an ideal straight line,
enabling accurate trace resampling and spectral extraction.  It uses bright yet
unsaturated point sources and the OPT model to establish reference spectrogram
positions.  Along each spectrogram, slices spaced by 10~pixels are collapsed in
the cross-dispersion direction and fitted with a Gaussian error function to
measure trace offsets $\delta y$ as a function of dispersion distance
$\delta x$, while retaining the profile widths for the \ac{PSF} model (see
below).  For each source, these measurements are fitted with a low-order
polynomial, providing a \emph{local} curvature model.  Since the curvature
varies across the \ac{FP}, its coefficients are then described globally using
2D polynomials in \ac{FP} coordinates; the resulting \emph{global} model allows
trace curvature to be predicted across the entire \ac{FP}.  The investigation
of \ac{DR1} data revealed occasional sub-pixel inaccuracies, potentially
related to metrology errors, dispersion direction jitter, and velocity
aberration effects, motivating ad hoc per-exposure adjustments (see
Sect.~\ref{sec:spectra-location}) before an improved calibration procedure is
developed for~DR2.

\paragraph{Point-spread function calibration.} 
This model (\texttt{DpdSirSpectralPsfModel}) estimates the intrinsic spectral
resolution $\sigma$ from the cross-dispersion widths of point-source
spectrograms measured during curvature calibration.  The measurements are
combined into five spectral bins and modelled with local (spectral) and global
(spatial) polynomials, describing $\sigma$ across the \ac{FP} and wavelength
range.

\paragraph{Inverse dispersion solution (IDS).} 
The last element of the geometric calibrations, the inverse dispersion solution
(\texttt{DpdSirIdsModel}), maps a wavelength $\lambda$ to its physical
displacement along the spectral trace for a given position on the sky.  It is
calibrated using dedicated observations of the planetary nebula SMC-SMP-20
\citep{Paterson-EP32}: for each grism-tilt configuration, the optical and
curvature models are used to extract spectra at different positions across the
\ac{FP}.  Gaussian fits to the reference emission lines provide their measured
positions, from which a \emph{local} wavelength solution is derived using a
low-order polynomial.  The resulting local coefficients are again modelled
spatially across the focal plane with 2D polynomials, yielding a \emph{global}
IDS model valid at any sky position.

\subsection{Spectro-photometric calibrations}

\paragraph{Detector scaling calibration.}
The detector-scaling (\texttt{DpdSirDetectorScaling}) procedure corrects signal
variations within and between detectors, caused by pixel-to-pixel differences
in \ac{QE}.  For \ac{DR1}, no dedicated in-flight calibration is available; the
correction instead combines ground-based calibration data with an
exposure-specific estimate of the zodiacal-light spectrum.

\paragraph{Relative flux calibration.} 
The relative flux calibration (\texttt{DpdSir\-Relative\-FluxScaling}) corrects
large-scale spatial variations in NISP throughput caused by optical
transmission, detector response, and vignetting.  It uses repeated observations
of bright stars at multiple \ac{FP} positions across all grism-tilt
configurations.  For each grism-tilt configuration, the calibration
simultaneously determines stellar intrinsic fluxes, smooth 2D detector response
patterns, and relative detector \ac{QE} and gain offsets.  For \ac{DR1}, the
response is found to be largely achromatic, so a wavelength-averaged correction
depending only on \ac{FP} position is adopted.  This correction improves the
consistency of repeated source measurements and reproduces the expected
vignetting pattern.  Comparisons to \textit{Gaia} \citep{2023A&A...674A...1G}
show that the correction scatter is below~0.7\%.

\paragraph{Absolute flux calibration.} 
The absolute flux calibration (\texttt{DpdSir\-Absolute\-FluxScaling}) converts
the measured instrumental signal into physical flux units using a sensitivity
function derived from the white dwarf star GRW+70,5824.  For \ac{DR1}, separate
sensitivity curves are produced for the various grism-tilt configurations from
80 repeated observations of the standard white dwarf star: the individual
spectra of the white dwarf are averaged (after pull-clipping), converted to
\si{e^{-}.s^{-1}.\AA^{-1}}, and divided by the corresponding CALSPEC reference
spectrum \citep{2020AJ....160...21B} after matching its sampling and spectral
resolution.  The sensitivity curve, which allows for a conversion from
instrumental to physical flux units, is assumed to be uniform across the
\ac{FP} and its stability is confirmed to better than~1\% over most of the
spectral range, with small edge-of-band variations.  Moiré fringing caused by
\ac{PSF} undersampling and spectrogram tilt introduces weak low-frequency
patterns, largely suppressed by averaging.  The formal relative uncertainty
remains below 1\% for most wavelengths, although it exceeds the 0.5\%
requirement in some cases, particularly for the blue grism.  This excess is
mainly attributed to a small fraction of slightly mispositioned bright-star
spectra and has little impact on the final pull-clipped sensitivity curves.

\section{Data-quality check and validation pipelines}
\label{sec:quality}

Throughout the SIR \ac{PF}, two data-quality-monitoring capabilities have been
implemented.  The first one relies on the flagging of certainly or potentially
problematic individual pixels within the individual dispersed NISP-S images (as
described in Sect.~\ref{sec:pre-processing}), as well as in each of the
extracted 2D spectrograms (these are not released as part of \ac{DR1}), the
individual (single-dither) and the combined 1D spectra (as described in
Sect.~\ref{sec:spectra-extraction}).  Once a problematic pixel has been flagged
within a certain data processing step, further steps along the pipeline can
refrain from using that pixel content, and therefore avoid the potential
disruption that using it would most likely create.  The second data-quality
monitoring is instead carried out a posteriori, using a combination of
data-quality measurements carried out during the SIR \ac{PF} run and a global
oversight step encoded into a specific \ac{DQC} pipeline, to decide whether the
overall data-quality of any given SIR \ac{PF} data product is within acceptable
limits, or should it instead be rejected (i.e., not be released for further
scientific analysis downstream from the SIR \ac{PF}).

The parameters derived by the \ac{DQC} pipeline are statistical estimators
computed either at detector level, for individual exposures, or at tile level,
for combined spectra, with the primary goal of quantifying the overall quality
of the wavelength and flux calibration of the given data product.  Their
computation relies on the usage of selected sources, such as bright stars, or
on well-defined regions of the sky, e.g.  background regions from which
defective or contaminated pixels have been excluded.  In most cases the
parameter being computed is defined as the robust \ac{RMS} (rRMS)\footnote{As
  defined in Eq.~(\ref{eq:rRMS}), see also \citetalias{Q1-TP006}.} of the
differences between the measured and the expected value (on the basis of the
most pertinent calibration data) of a given spectral feature (like the
wavelength of a given spectral line, or the spectroscopic flux at a given
wavelength).  All \ac{DQC} parameters are evaluated dynamically within each
\ac{PE} as part of the scientific pipelines run, and are subsequently stored in
the XML metadata associated with each data product.  A dedicated \ac{DQC}
pipeline then uses these stored values to generate detailed diagnostic reports,
organised in several tests, based on one or more \ac{DQC} parameters.

The \ac{DQC} parameters serve two complementary purposes: (i) monitoring data
quality throughout the processing chain through quantitative diagnostics of the
data products, and (ii) validating the results prior to their ingestion into
the \Euclid \ac{SAS}\footnote{\url{https://eas.esac.esa.int/sas/}}.
The main tests and associated \ac{DQC} parameters computed for the different
data products in the \ac{DR1} are summarised in Appendix~\ref{appdx:dqc}, with
particular emphasis on those used to validate the data and approve their
ingestion into the \ac{SAS}.  The data-quality results are presented in
Sect.~\ref{sec:data-quality-results}.

\section{The DR1 data release}
\label{sec:DR1}

Within the public Euclid \ac{DR1} the spectroscopic data that are made
available include both \ac{EWS} RGS-only and \ac{EDS} BGS plus RGS observations
\citep{DR1-TP001}.  All the released data have been processed using a fixed
version of the SIR PF (pipeline version 6.0.2), tuned to produce the best
possible results for the main scientific probe of the \Euclid mission, i.e. the
cosmology-oriented data analysis.  As a result, other types of data analysis,
linked with legacy science objectives, might end up requiring some extra
analysis effort in extracting all the information available in the original
spectroscopic data. Details about the \ac{DR1} products are available within
the \Euclid{} SGS Data Products Description Documentation DR1-Foundation
Edition\footnote{\url{https://euclid.esac.esa.int/dr/dr1/dpdd/sirdpd/sirindex.html}}.

\subsection{SIR data products}
\label{sec:data-products}

Two SIR scientific products are available from the \ac{SAS}:
\begin{itemize}
\item \texttt{DpdSirScienceFrame} (\path{SCIFRM_BKGSUB}): the SIR science
  frames, preprocessed and background-subtracted dispersed images with
  approximate \ac{WCS} set from commanded pointing coordinates;
\item \texttt{DpdSirCombinedSpectra} (\path{COMBSPEC}): the SIR 1D spectra,
  decontaminated, wavelength- and flux-calibrated, integrated, both
  single-dither and combined, of sources selected from the input MER source
  catalogue.
\end{itemize}
Both are stored as multi-extension FITS files, with data-quality information
stored within the same files as the science data.

The science frames provide an opportunity to explore the full two-dimensional
distribution of the dispersed light from each object in the NISP \ac{FoV}.  An
example of their potential to derive spatially resolved emission lines maps for
galaxies is presented in \cite{DR1-Gabarra}.  One limitation that potential
users of these data should be aware of is the fact that the available \ac{WCS}
provided within the released frames is only an approximate one, not taking into
account the telescope pointing corrections introduced during the SIR \ac{PF}
initialisation, nor the optical distortions used by the SIR \ac{PF} to derive
the location of each object spectrogram on the \ac{FP} (see
Sect.~\ref{sec:spectra-location} for details).  The 1D combined spectra provide
both the best available estimate of an object spectrum (subject to the input
catalogue limitations discussed in Sect.~\ref{sec:input-data}), obtained as the
combination of the available single exposure spectra
(Sect.~\ref{sec:spectra-combination}), and the individual spectra that were
used in the combination step.  The combined spectrum is then used within the
SPE \ac{PF} to carry out redshift and other spectroscopic features measurements
\citep[see][]{DR1-TP025}, while the individual single-exposure spectra provide
an opportunity to verify the reliability of any spectral feature visible in the
combined spectrum, and the results of the decontamination procedure
(Sect.~\ref{sec:spectra-decont}).

\subsection{Statistics}
\label{sec:statistics}

\begin{figure}
  \centering
  \includegraphics[width=\linewidth]{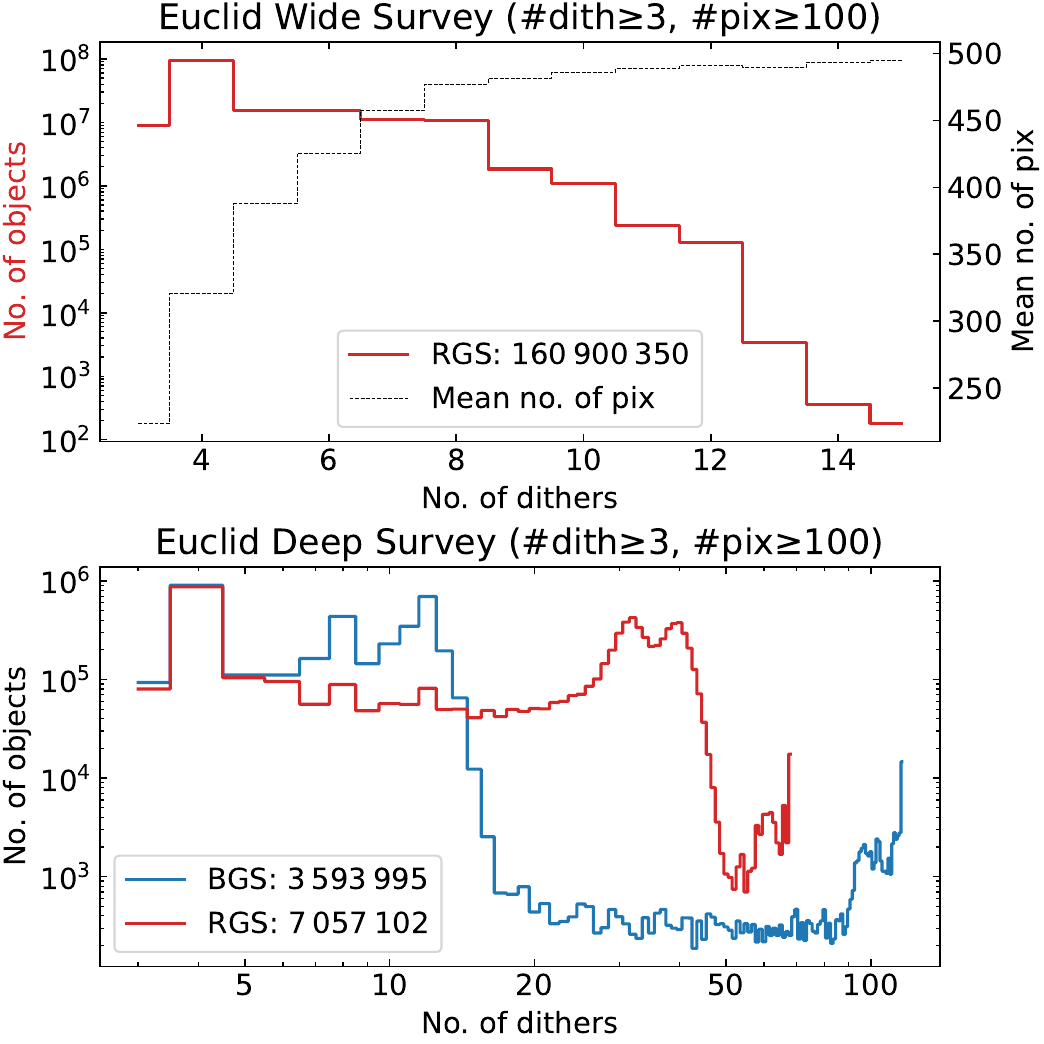}
  \caption{\emph{Top}: distribution, in the \ac{EWS} component of \ac{DR1}
    (including only RGS observations), of the number of combined spectra
    originating from at least three dithers and with at least 100 `valid'
    pixels, plotted as a function of the number of dithers contributing to the
    combination; the mean number of valid pixels is shown as a dashed line.
    \emph{Bottom}: distribution of the number of combined spectra for the
    \ac{EDS} component of \ac{DR1} (separately for the BGS and RGS
    observations).}
  \label{fig:dr1-sample}
\end{figure}

A total of \num{19395} spectroscopic \ac{EWS} RGS exposures, and \num{7462}
\ac{EDS} BGS+RGS exposures have been processed in the build-up of the \ac{DR1}.
This translated into the construction of \num{10211} sets of 1D~combined
spectra (one set per MER tiles) in the \ac{EWS}, and of \num{4499} sets in the
\ac{EDS}, divided among 3767 RGS and 732 BGS ones.  Within these sets it is
possible to find close to 161 millions of good-quality combined \ac{EWS} RGS
spectra (i.e., originating from at least three separate spectroscopic
exposures, and with at least 100 `valid' pixels, defined as pixels not flagged
as \path{NOT_USE} or \path{ABS_FLUX}).  The number of similarly selected
\ac{EDS} combined spectra is approximately 3.6 millions (BGS) and 7 millions
(RGS).  A visual summary of the distribution of individual spectroscopic
exposures available for the construction of these combined spectra is presented
in Fig.~\ref{fig:dr1-sample}.  If we do not take into account the above
mentioned selection criteria for the definition of good quality spectra, we
have close to 309 million spectra that have been processed and released.

\begin{figure}
  \centering
  \includegraphics[width=0.8\linewidth]{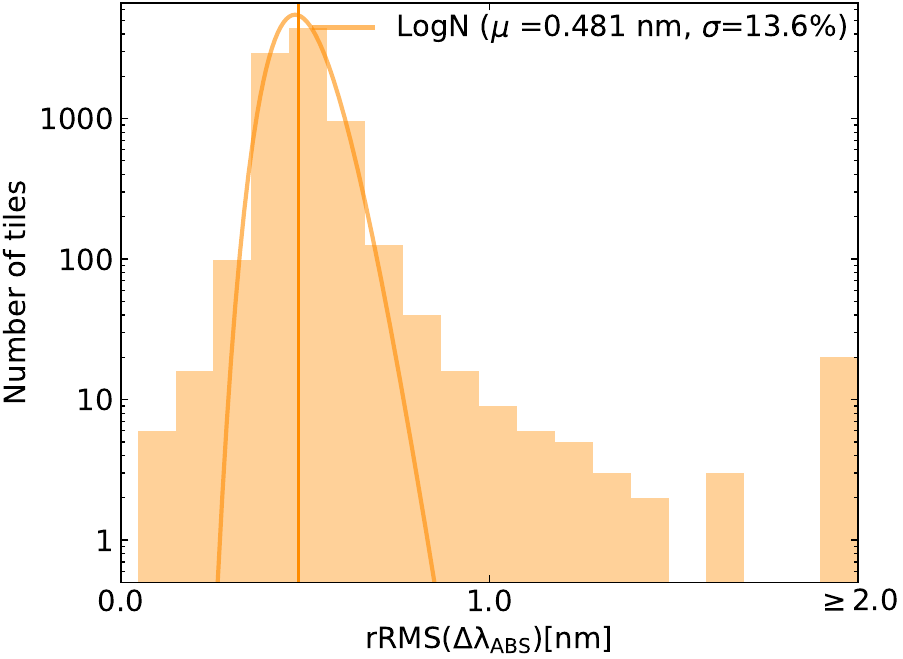}
  \includegraphics[width=0.8\linewidth]{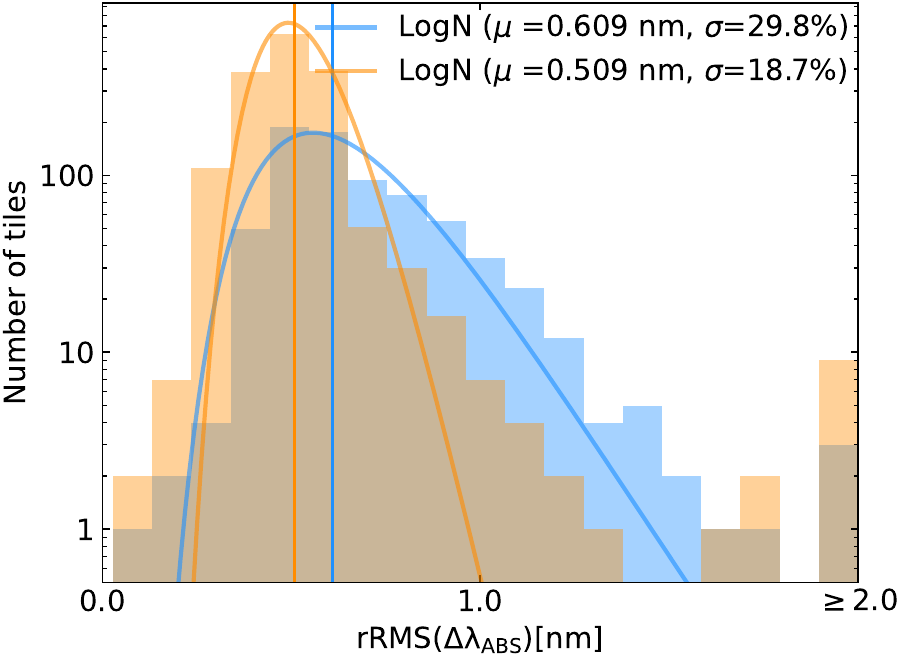}
  \caption{\emph{Top}: Distribution of the robust \ac{RMS} of the reference
    absorption-line wavelength offsets measured from the combined 1D spectra,
    $\rRMS(\Delta \lambda_{\text{ABS}})$, for the \ac{EWS} tiles of the
    \ac{DR1} release (\texttt{DataSetRelease = DR1\_R2}).  \emph{Bottom}: Same
    as the top panel, but for the subset of the \ac{DR1} \ac{EDS} tiles
    (\texttt{DataSetRelease = DR1\_R1}) observed with both the RGS (orange) and
    the BGS (cyan) grisms (COSMOS, EDF-F, EDF-N).}
  \label{fig:dqc_wavecal_hist}
\end{figure}

\begin{figure}
  \centering
  \includegraphics[width=0.8\linewidth]{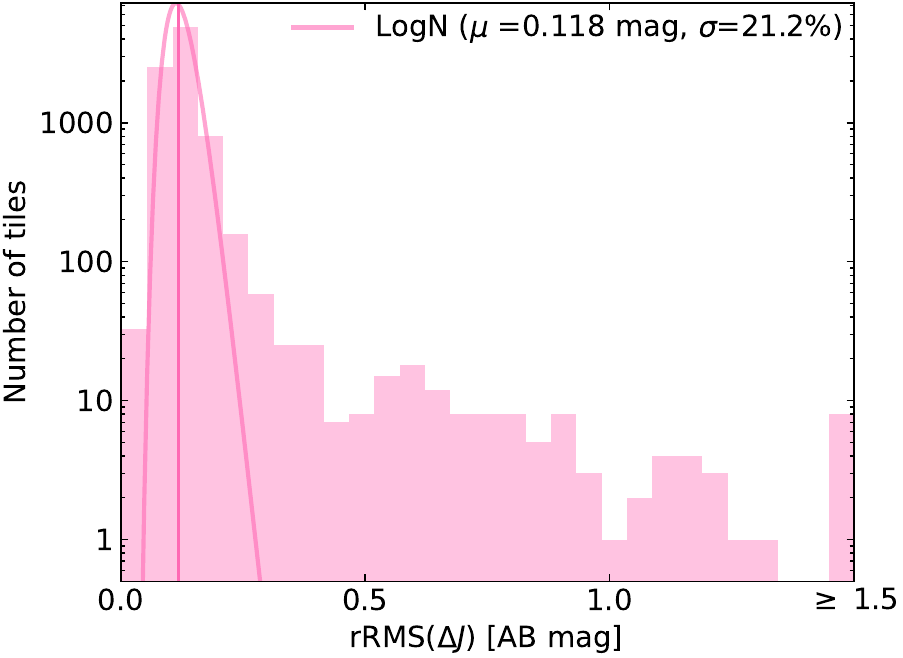}
  \includegraphics[width=0.8\linewidth]{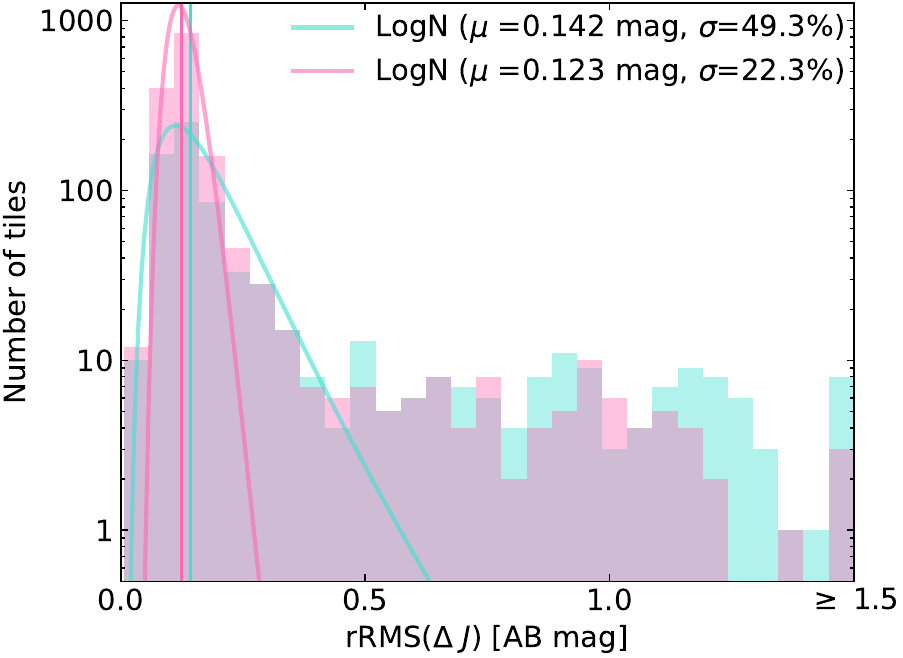}
  \caption{\emph{Top}: Distribution of the robust \ac{RMS} of the $J$-band
    magnitude differences, $\rRMS(\Delta J)$, where $\Delta J = J_{\text{spec}} - \JMASS$ 
    for the \ac{DR1} \ac{EWS} tiles.  \emph{Bottom}: Same as the top panel, but for 
    the \ac{DR1} \ac{EDS} field tiles observed with both the RGS (pink) and the BGS
    (turquoise) grisms (COSMOS, EDF-F, EDF-N).}
  \label{fig:dqc_fluxcal_hist}
\end{figure}

\subsection{Data-quality results}
\label{sec:data-quality-results}

The validity of \texttt{DpdSirScienceFrame} products is evaluated using three
\ac{DQC} parameters and the associated tests, described in detail in
Appendix~\ref{appdx:dqc}.  Most processed frames meet the validation criteria,
with a fraction of about 2\% (for the \ac{EDS}) and about 0.5\% (for the
\ac{EWS}) raising some warning.  Nevertheless, all pointings have been
validated because of three main reasons: first, there was no conclusive
evidence of complete failure in the processing of the frames; second, further
checks are in place to deal with the quality of spectra extracted from these
frames, and therefore the risk of releasing very low quality spectroscopic data
is extremely low even when neglecting the warnings at the frames level; and
finally because the frames retain potential scientific value, even under poor
overall calibration accuracy, for specific analyses targeting particular
objects.

The validity of the \texttt{DpdSirCombinedSpectra} products is also evaluated
on three \ac{DQC} parameters and the associated tests, designed primarily to
quantify the average accuracy of the wavelength and flux calibration, and
described in detail in Appendix~\ref{appdx:dqc} as well. All the combined
spectra in a tile are declared invalid if any single test is not successful.

The first validation criterion verifies that the tile contains at least one
valid spectrum, defined as a spectrum with more than 5\% of valid pixels (as
defined in Sect.~\ref{sec:statistics}).  This criterion identifies and excludes
empty tiles or tiles containing only invalid spectra.  As a result, 58 tiles
from the \ac{EWS} and 60 tiles from the \ac{EDS} are excluded, most of them
located at the edges of the observed fields (these correspond to 0.6\% and
1.3\% of the processed tiles, respectively).

The second criterion assesses the wavelength calibration using the rRMS of the
differences between the measured and expected central wavelengths of strong
absorption lines ($\Delta \lambda_{\text{ABS}}$, in~nm) in the spectra of
unsaturated bright stars identified in each tile.  The number of stars,
$N_{\text{stars}}$, ranges from zero in empty or partially covered edge tiles
to several hundred, typically 200 for \ac{EWS} RGS, 150 for \ac{EDS} RGS, and
70 for \ac{EDS} BGS tiles.  Figure~\ref{fig:dqc_wavecal_hist} shows the
distribution of $\rRMS(\Delta \lambda_{\text{ABS}})$ for the \ac{DR1} \ac{EWS}
tiles (top panel) and for a subset of \ac{EDS} tiles observed with both the RGS
and BGS grisms, namely those in the COSMOS, EDF-N, and EDF-F fields (bottom
panel).  The median rRMS, $\mu$, corresponds to approximately \SI{0.5}{nm} for
RGS and \SI{0.6}{nm} for BGS observations.  The bulk of the distributions are
well described by log-normal \acp{PDF}, for which
$\ln(\rRMS) \sim \mathcal{N}(\log\mu, \sigma^2)$, where $\sigma$ is the
standard deviation in log-space.  Most outliers, corresponding to tiles with
$\ln(\rRMS) > \ln\mu + 5\sigma$, are associated with insufficient statistics in
the \ac{DQC} computation, typically with fewer than 10--20 stars.  Overall, no
tile was flagged as invalid based on wavelength calibration alone.

The third criterion assesses flux calibration accuracy using the rRMS of the
offset $\Delta J$ between the $J$-band magnitude derived from the spectrum 
continuum ($J_{spec}$) and that reported in the 2MASS catalogue ($\JMASS$), 
in AB magnitudes.  
The analysis is restricted to unsaturated bright stars with sufficient spectral
coverage around the \JMASS effective wavelength, resulting in fewer stars than
for the wavelength calibration test, with averages of approximately 65 per
\ac{EWS} tile and 45 per \ac{EDS} tile.  Figure~\ref{fig:dqc_fluxcal_hist}
shows the resulting $\rRMS(\Delta J)$ distribution for the same
\ac{EWS} and \ac{EDS} tiles as in Fig.~\ref{fig:dqc_wavecal_hist}.  The median
rRMS is 0.12 and 0.14 AB~mag for RGS and BGS observations, respectively.  As
for wavelength calibration, many outliers are associated with measurement
fluctuations arising from insufficient statistics.  A post-validation
inspection of a subset of outlier tiles with sufficient statistics (more than
15 stars available for the test) revealed anomalies in the spectra of the
brightest stars ($\JMASS < 15$) used to compute the \ac{DQC} parameter
(primarily a continuum shape which does not match known spectral types),
possibly related to some limitation in the non-linearity correction of the NISP
data at the brightest counts levels.  Galaxies and fainter stars spectra are
not affected by this problem, suggesting that a failure of the
$\Delta J$ \ac{DQC} test does not necessarily indicate a flux
calibration failure.  We therefore adopted a conservative approach, flagging as
invalid only the most extreme outlier tiles, with
$\rRMS(\Delta J) > 1$ and $N_{\text{stars}} > 20$.  This resulted
in the invalidation of 7 tiles from the \ac{EWS} and 78 tiles from the \ac{EDS}
(these correspond to 0.07\% and 1.8\% of the processed tiles, respectively).

\begin{figure*}
  \sidecaption
  \includegraphics[width=12cm]{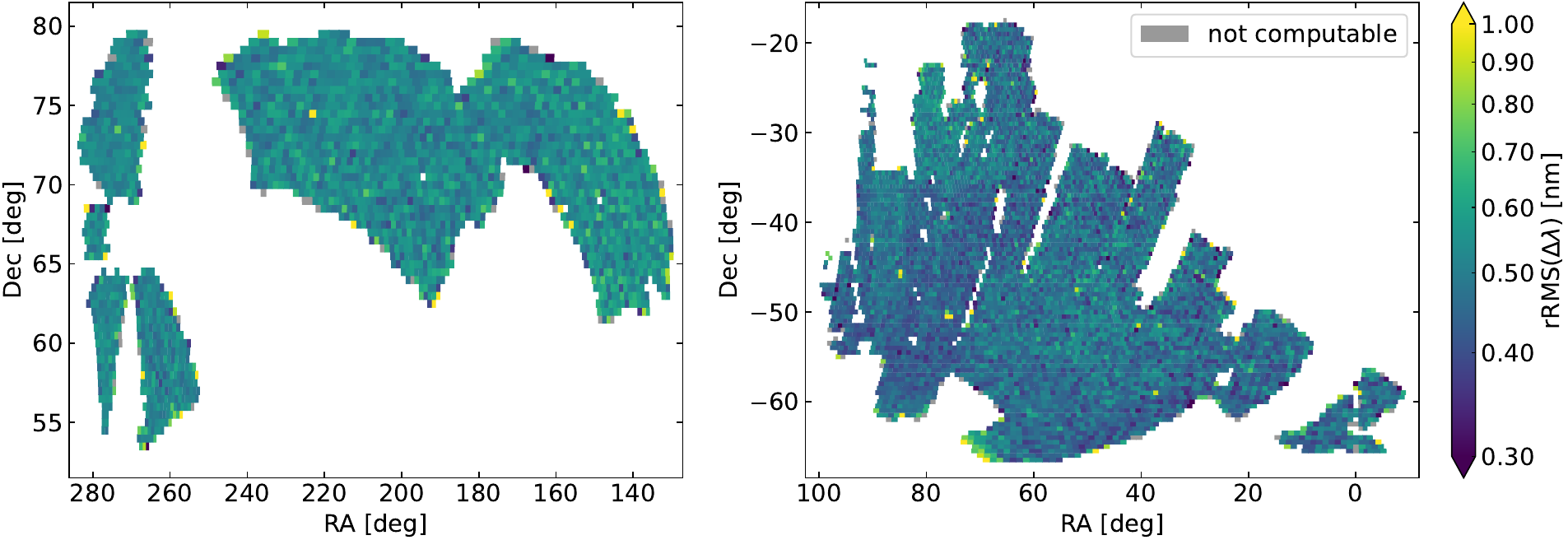}
  \caption{Distribution of the \ac{DQC} parameter
    $\rRMS(\Delta\lambda_{\text{ABS}})$ for the combined 1D spectra of the
    \ac{DR1} \ac{EWS} tiles observed with the RGS, shown separately for the
    northern (left, 2125 tiles) and southern (right, 6685 tiles) hemispheres.
    Tiles with no valid spectra for which the parameters cannot be computed,
    are shown in grey.}
  \label{fig:dqc_Abs_skymap}
\end{figure*}

\begin{figure*}
  \sidecaption
  \includegraphics[width=12cm]{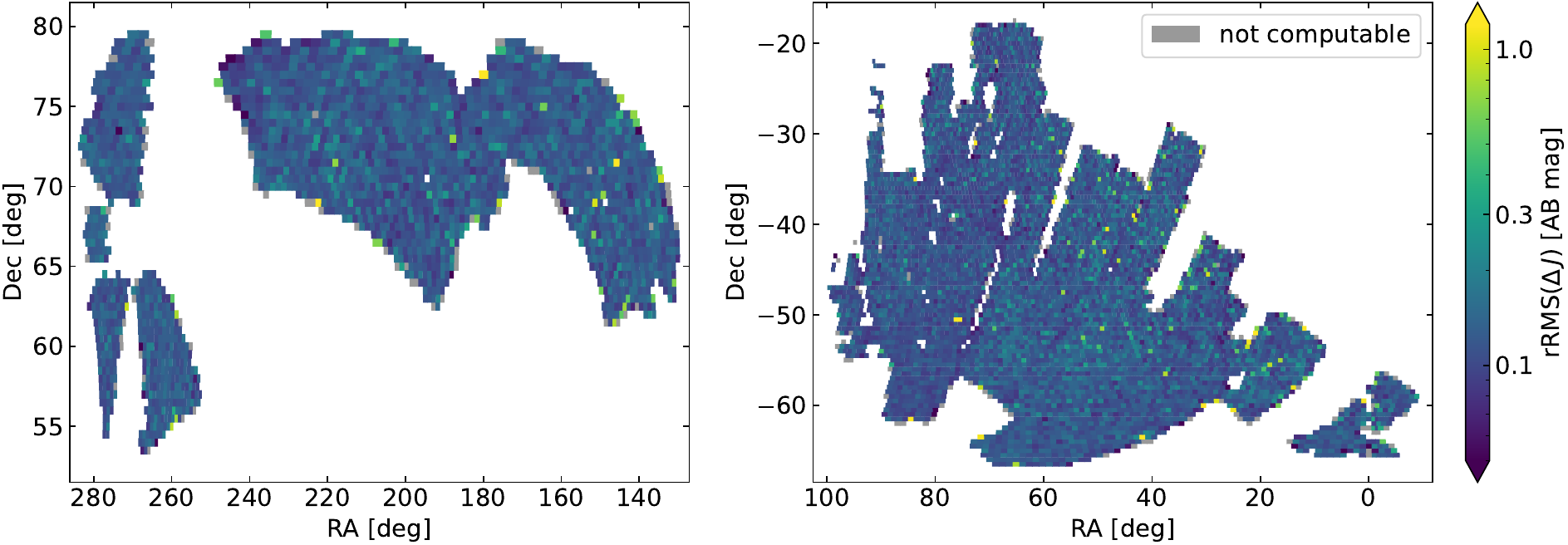}
  \caption{As in Fig.~\ref{fig:dqc_Abs_skymap}, but for the
    $\rRMS(\Delta J)$ \ac{DQC} parameter.}
  \label{fig:dqc_J2M_skymap}
\end{figure*}

Figures~\ref{fig:dqc_Abs_skymap} and \ref{fig:dqc_J2M_skymap} show the spatial
distributions of $\rRMS(\Delta\lambda_{\text{ABS}})$ and
$\rRMS(\Delta J)$, respectively, across the \ac{DR1} \ac{EWS} area.
Each figure is split into the northern and southern hemispheres, with each
pixel corresponding to a single tile.  The colour maps show that both \ac{DQC}
parameters are distributed fairly homogeneously across the \ac{DR1} observed
area.  Only a small difference in wavelength calibration accuracy is visible
between the northern and southern hemispheres.  The distribution is more
homogeneous in the north, where $\rRMS(\Delta\lambda_{\text{ABS}})$ typically
ranges from 0.5 to \SI{0.7}{nm}, whereas darker tiles, with values between 0.3
and \SI{0.4}{nm}, are more frequent in the south.  This difference is driven by
the median of $\Delta\lambda_{\text{ABS}}$, which is centred around
\SI{0.3}{nm} for northern tiles and contributes to the resulting
$\rRMS(\Delta\lambda_{\text{ABS}})$.  In contrast, the median of
$\Delta\lambda_{\text{ABS}}$ for southern tiles is centred around zero (see
also Fig.~\ref{fig:dqc_rRMS}).  Finally, as noted above, outlier tiles are
often located near the edges of the observed fields, where the number of stars
is insufficient for robust statistical measurements.

\subsection{Identified issues and shortcomings}
\label{sec:identified-issues}

A few issues affecting the released data products have been identified during
some of the in-depth data analysis steps carried out after the completion of
the \ac{DR1} data processing with the SIR \ac{PF}, and therefore these
limitations are present in the data being released as part of the Euclid
\ac{DR1}.  As of this writing, they include:
\begin{itemize}
\item The telescope pointing stored in the \texttt {DpdSirScienceFrame}
  \ac{WCS} info is the commanded pointing, and not the reconstructed one
  actually used for the spectra location and extraction; the two can differ by
  up to 2 to \ang{;;3}.
\item An error in the zeroth-order masking procedure is resulting
  in a ~700-pixel wide domain at the edge of the NISP \ac{FoV} (the part imaged
  onto the right edge of detectors DET4x for grism RGS000 observations, and
  onto the left edge of detectors DET1x for grism RGS180 observations) where
  the 0th-orders are just not masked out; this problem is affecting
  approximately 8 to 10\% of each exposure sky area.
\item Low-level spectral oscillations (`wiggles') are present in the
  single-dither resampled spectra of point-sources when the observation is
  carried out with tilted grisms (see discussion in
  Sect.~\ref{sec:spectra-extraction}).
\item A few objects have been identified for which some centring issues is
  affecting the photometric thumbnails used to compute the
  cross-dispersion object profile, which is then used for the optimal
  extraction of the spectrum, leading to some spectroscopic flux
  underestimation, and a loss of \ac{S/N} in the spectra of affected targets.
  The fraction of objects affected by this problem is estimated to be below
  1\%, but a complete investigation of the problem has not been completed yet.
\end{itemize}

Another feature of the spectroscopic \ac{DR1} release worth being aware of,
although it does not necessarily implies a problem with the released
data products, is the fact that no time-dependent variations have been taken
into consideration for any of the calibrations used in the SIR \ac{PF}.  In
practice, all calibrations used for the \ac{DR1} release have been derived from
observations carried out during \Euclid performance-verification phase, which
took place in~2023.  This might introduce some small fluctuations in the flux
calibration of the released spectra, resulting from a time-varying ice
contamination affecting the \Euclid instruments.  The effects of this
contamination on the NISP sensitivity have been shown to be
wavelength-dependent, with an almost negligible impact within the RGS
wavelength range, but a somewhat more significant impact at the BGS wavelengths
\citep[see][for details]{DR1-TP026b}.

\section{Conclusions and planned future work}
\label{sec:conclusion}

The Euclid \ac{DR1} data release includes a rather large spectroscopic data
set, with approximately 170 million good quality spectra (and 309 million total
spectra) being part of the release.  These are spectra that are obtained
combining at least three separate individual observations of a given object,
and that include at least 100 good pixels per spectrum.  This data set is
specifically optimised for cosmological analysis work, and to produce the best
possible results in terms of the completeness and purity of redshift
measurements.  As the spectra can be incorporated in many other legacy science
projects, it would be extremely important to carry out an in-depth validation
of any spectroscopic sample used for a given project, to make sure that the
adopted sample selection (possibly somewhat different from the one discussed
here) is producing a reliable spectra collection, reasonably tuned to the
project goals.

Significant improvements to the spectroscopic data handling SIR pipeline have
been put in place since the previous (and significantly smaller) Q1 data
release \citepalias[see][]{Q1-TP006}.  These include masking pixels affected by
persistent signal in the raw NISP data-frames, introducing an optimal
extraction procedure in the creation of the extracted 1D spectra, some
adjustment in the parameters regulating the combination of individual exposure
spectra to create the final combined spectrum for each observed object present
in the input photometric catalogue (down to a limiting magnitude of
$\HE < 23.5$), improvements in the masking of zeroth-order spectra and of the
de-contamination procedure used to remove contaminating signal from
neighbouring objects from the 2D spectrogram of a given astronomical object,
and improvements in the calibrations that are applied to the spectroscopic data
\citepalias[see][]{DR1-TP024}.

Still, the released data contain a few documented shortcomings, as discussed in
Sect.~\ref{sec:identified-issues}, and active development work is already
ongoing to remove these limitations, and to add further improvements to the SIR
pipeline.  The most important developments include new procedures for the
background estimation, the zeroth-order masking (notably to keep track of the
diffraction spikes visible in the zeroth-order spectra of bright stars), the
introduction of velocity aberration and heliocentric motion corrections for the
spectra wavelength calibration, and the handling of residual rotation in the
spectral traces, linked to uncertainties in the NISP grism wheel positioning.

With these planned improvements it is expected that the future \Euclid
spectroscopic releases will not only provide a significantly larger sample,
but also even higher quality and overall reliability for any set of spectroscopic
measurements than what has been achieved with the current \ac{DR1}.


\begin{acknowledgements}
  Funded by the European Union – Next Generation EU, Mission 4 Component 1
  Large Scale Lab (LaScaLa), CUP C53D23001390006. 

  \AckDRone                     
  \AckEC                        

  This publication makes use of data products from the Two Micron All Sky
  Survey, which is a joint project of the University of Massachusetts and the
  Infrared Processing and Analysis Center/California Institute of Technology,
  funded by the National Aeronautics and Space Administration and the National
  Science Foundation.

  In the development of our pipeline, we acknowledge use of the Python
  libraries Numpy 
  \citep{2020Natur.585..357H}, Scipy 
  \citep{2020NatMe..17..261V},
  Matplotlib 
  \citep{2007CSE.....9...90H}, Astropy 
  \citep{astropy_2013, astropy_2018, astropy_2022} and
  Pandas 
  \citep{pandas_devel_2024}.
\end{acknowledgements}


\bibliography{Euclid, DR1, sir}


\begin{appendix}

\section{Data quality analysis}
\label{appdx:dqc}

\subsection{Data quality control tests}

In this appendix, we summarise the main quality control tests and associated
\ac{DQC} parameters computed for the different data products.  Only a subset of
these tests, mostly those performed on the combined spectra and marked with a
star below, is used for data validation and to approve the ingestion of the
corresponding products into the \ac{SAS}.  This validation relies on the
relevant \ac{DQC} parameters stored in the product metadata.  Control tests
marked with a * are the ones used for the final validation of the SIR
data products.

\paragraph{SIR science frames} (\texttt{DpdSir\-Science\-Frame}).
\begin{description}
\item[MER catalogue coverage.]  The overlap between the area covered by the MER
  catalogue tiles and the footprint of the spectroscopic frame is crucial for
  the correct processing of the SIR \ac{PF}, and it is one of the first tests
  performed by the \ac{DQC} pipeline.  Even partial coverage of the footprint
  by the catalogue could result in an incorrect background estimate and in
  missed source identifications, causing issues throughout the whole processing
  chain, up to the spectra extraction and combination.  The test passes if the
  frame coverage exceeds 98\%, with no more than two dither exposures being
  incompletely covered within a~\ac{ROS}.  If the test fails, a warning is
  issued, but the lack of coverage does not, by itself, invalidate the Science
  Frame, which may still meet the requirements.

\item[Background pixel fraction.]  Test based on the \emph{background pixel
    fraction} parameter defined as
  \begin{equation}
    \label{eq:1}
    f_{\text{BK\_PIX}} = N_{\text{BK\_PIX}}/N_{\text{TOT\_PIX}}\;,
  \end{equation}
  that is the ratio of the number of valid pixels used for background
  estimation (see Sect.~\ref{sec:qe_background}) to the total number of pixels
  for each detector.  Typical values are expected in the range $[0.01, 0.5]$.
  A lower background pixel fraction may indicate issues with the data, such as
  an excessive number of invalid pixels, while values above this range may
  result from a low number of sources identified in the detector area, most
  likely due to either a partial coverage by, or a lack of sources within the
  MER catalogue.  In either case, inaccurate background subtraction may result.

\item[Background value.]  This test includes the verification of two \ac{DQC}
  quantities: (i) the \emph{background residuals}, and (ii) the
  \emph{background pull value}, defined as
  \begin{equation}
    \label{eq:2}
    \text{Res}_{\text{BK}} =
    \frac{|\text{med (BKsub\_value)}|}{\text{BK\_value}}\;,
  \end{equation}
  i.e. the absolute ratio of the median computed from the background pixels
  after background subtraction to the (subtracted) background value for each
  detector, and
  \begin{equation}
    \label{eq:3}
    \text{Pull}_{\text{BK}} = \frac{\left|\text{BK\_value} -
        \text{med} \left\{ \text{BK\_value}_k \right\}_{k=1}^{16} \right|}{%
      \text{sMAD} \left\{ \text{BK\_value}_k \right\}_{k=1}^{16}}\;,
  \end{equation}
  i.e. the absolute difference between the background value of each detector
  and the median background value, normalised by the \ac{sMAD}, where the
  median and \ac{sMAD} are computed over all 16 detectors in the same frame.

  We consider the background subtraction to be accurate for
  $\text{Res}_{\text{BK}} < 3\%$.  In contrast, a value of
  $\text{Pull}_{\text{BK}} > 4$ may indicate an anomalous background value for
  a single detector compared to the others in the same frame.  Values above the
  respective thresholds for both \ac{DQC} parameters generally do not, by
  themselves, result in the invalidation of the science frame.
\end{description}

\begin{figure}
  \centering
  \includegraphics[width=0.8\linewidth]{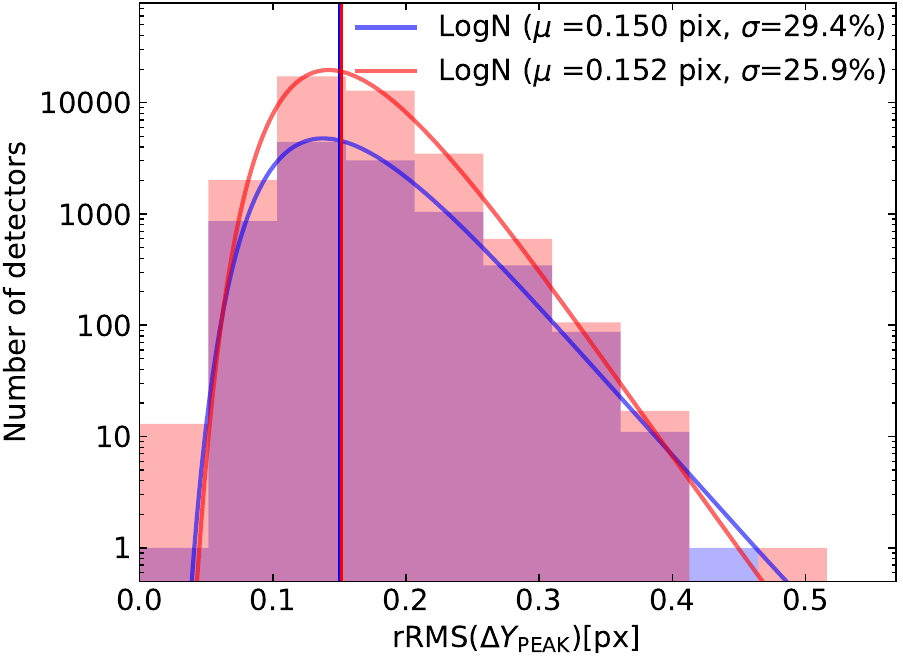}
  \caption{Distribution of the robust \ac{RMS} of the cross-dispersion
    peak-position offsets $\rRMS(\Delta Y_{\text{peak}})$ in the RGS (1492
    pointings, red) and BGS (596 pointings, blue) grisms in the COSMOS, EDF-F,
    and EDF-N fields.  Since the results are not significantly chromatic, we
    show the robust \ac{RMS} averaged over the seven wavelengths.  The vertical
    solid lines are the median of the distributions, and the solid curves are
    the log-normal \acp{PDF}.  }
  \label{fig:dqc_trace}
\end{figure}

\paragraph{Spectra location} (\texttt{DpdSir\-LocationTable}).
\begin{description}
\item[Tilt difference.]  The difference between the nominal grism tilt
  ($0, -4, 180, +4$~deg) and the tilt measured by the pipeline is required to
  satisfy $\Delta\theta < \SI{0.15}{deg}$, for each science frame.  On average,
  the measured difference is well below this threshold, with
  $\Delta\theta < \SI{0.07}{deg}$.  The tilt measurement is obtained by
  computing the slope of a straight line best approximating the peak position
  of the spectral trace for bright point-like objects (see
  Sect.~\ref{sec:spectra-location} for details).

\item[Pointing adjustment.] As described in \citetalias{DR1-TP024}, a pointing
  adjustment is performed for each frame by comparing the positions of
  zeroth-order spectra of bright stars measured on the four central detectors
  with those predicted by the OPT model.  The procedure is iterated twice, with
  each iteration consisting of a roto-translation followed by a recomputation
  of the OPT model.  The accuracy of the procedure is assessed by verifying
  that the measurements are performed on a sufficiently large fraction of the
  available zeroth orders ($F_{\text{0th}} > 70\%$) and that the second
  refinement requires only small corrections to both the rotation
  ($\Delta\phi_{\text{REF}} < \SI{0.1}{deg}$), and the translations
  ($\Delta X_{\text{REF}}, \Delta Y_{\text{REF}} < \SI{1}{px}$).  Also in this
  case the second refinement adjustments are always well below the given
  thresholds.

\item[First-order position.] The accuracy of the first-order spectral positions
  is evaluated for bright stars ($12 < \JMASS < 16$) in each detector,
  following the same approach adopted to derive the first-order calibration
  \citepalias[see][]{DR1-TP024}.  The associated \ac{DQC} parameter is defined
  as the rRMS of the differences, in pixels, between the positions of strong
  absorption features predicted by the location table and those measured along
  the first order spectrograms in the dispersion direction,
  \begin{equation}
    \label{eq:4}
    \rRMS(\Delta X_{\text{ABS}}) =
    \rRMS(X_{\text{ABS, MEAS}} - X_{\text{ABS, REF}})\;.
  \end{equation}
  The reference features considered are \ion{Mg}{I} $\lambda\SI{1504}{nm}$ and
  Pa\,$\beta$ $\lambda\SI{1282}{nm}$ for the RGS and BGS, respectively.  Values
  of $\rRMS(\Delta X_{\text{ABS}}) > \SI{1.4}{px}$ are flagged as warnings.
  However, this \ac{DQC} parameter is used only for diagnostic purposes and is
  not, by itself, sufficient to invalidate a data set.

\item[Trace peak position.]  This test evaluates the accuracy of the predicted
  spectrogram traces at all wavelengths along the cross-dispersion direction,
  probing the validity of the spectral location with respect to the CRV model
  \citepalias[see][for details]{DR1-TP024}.  The \ac{DQC} parameters are
  computed for bright stars ($12 \leq \JMASS \leq 16$) in each detector as the
  rRMS of the differences ($\Delta Y_{\text{peak}}$), in~pixels, between the
  measured and predicted peak positions of the cross-dispersion profiles along
  the spectrograms at seven different wavelengths,
  \begin{equation}
    \label{eq:5}
    \rRMS(\Delta Y_{\text{peak}}) =
    \rRMS(Y_{\text{peak, MEAS}} - Y_{\text{peak, REF}})\;.
  \end{equation}
  As mentioned in Sect.~\ref{sec:spectra-location}, during the \ac{DR1}
  production, these \ac{DQC} results showed that the CRV model did not always
  achieve the required accuracy, which is crucial for optimal extraction.  An
  additional \emph{ad hoc} correction was therefore applied to each detector,
  based on the median $\Delta Y_{\text{Peak}}$ measured for bright stars at the
  median central wavelength.  This correction brought the \ac{DQC} values
  within the required range \citepalias[i.e.,
  $\rRMS(\Delta Y_{\text{Peak}}) \leq \SI{0.3}{px}$, see][]{DR1-TP024}.  As an
  example, Fig.~\ref{fig:dqc_trace} shows the distribution of
  $\rRMS(\Delta Y_{\text{Peak}})$ across all detectors in the 1492~RGS and
  596~BGS pointings observed in the \ac{EDS} COSMOS, EDF-F, and EDF-N fields.
  The median rRMS is \SI{0.15}{px}, with only a small fraction of exposures
  exceeding the threshold.
\end{description}

\paragraph{Extracted and combined spectra}
(resp. \texttt{DpdSir\-Extracted\-Spectra\-Collection} and
\texttt{DpdSir\-Combined\-Spectra}).
\begin{description}
\item[Combined statistics*.] This test is performed only on the combined data
  products and checks the number of valid spectra in each tile, with the main
  purpose of preventing empty tiles from being ingested into the \ac{SAS}.  A
  spectrum is considered valid if more than 5\% of its pixels are valid,
  i.e. not flagged as \path{NOT_USE} or \path{ABS_FLUX}.  Tiles with no valid
  spectra are flagged as invalid.

\item[Wavelength calibration*.] This test evaluates the overall accuracy of the
  wavelength calibration, based on the difference (in~nm) between the measured
  and expected positions of strong absorption features in bright stars
  ($12 \leq \JMASS \leq 16$).  The reference features are the same as those
  used for the first-order position test, namely \ion{Mg}{I} and Pa\,$\beta$
  for the RGS and BGS, respectively.  The associated \ac{DQC} parameter is
  derived for both single-dither and combined data products as
  \begin{equation}
    \label{eq:6}
    \rRMS(\Delta\lambda_{\text{ABS}}) =
    \rRMS(\lambda_{\text{ABS, MEAS}} - \lambda_{\text{ABS, REF}})\;.
  \end{equation}
  For combined spectra validation, tiles with
  $\rRMS(\Delta\lambda) \geq \SI{2}{nm}$, computed using more than 20~stars,
  are flagged as invalid.

\item[Flux calibration*.]  The reliability of the flux calibration is assessed
  through the difference between magnitudes measured from the spectra in a
  \SI{50}{nm}-wide region around the \JMASS effective wavelength
  (\SI{1235}{nm}) for bright stars with $12 \leq \JMASS \leq 16$ and those from
  the \JMASS catalogue.  The test is based on the \ac{DQC} parameter
  \begin{equation}
    \label{eq:7}
    \rRMS(\Delta J) = \rRMS(J_{\text{spec}} - \JMASS)\;,
  \end{equation}
  computed for both extracted (single-dither) and combined 1D spectra, with
  parameter values stored in the corresponding data products for each detector
  and tile, respectively.  The \ac{DQC} quantities derived for combined spectra
  are used for data validation, with tiles having
  $\rRMS(\Delta J) \geq 1$~mag, computed using more than 20 stars,
  flagged as invalid.
\end{description}

\subsection{Derivation and interpretation of the robust RMS}

The robust RMS, referred to as rRMS throughout the paper, provides a useful
single metric for evaluating each \ac{DQC} parameter.  It is obtained by
extending the König–Huygens formula, combining the median and \ac{sMAD} in
quadrature,
\begin{equation}
  \label{eq:rRMS}
  \rRMS = \sqrt{\text{median}^2 + \text{sMAD}^2}\;.
\end{equation}

Its distribution depends on the underlying distributions of the median and
\ac{sMAD}.  Since the \ac{DQC} parameters used for data quality assessment are
defined as differences between measured and expected quantities, their medians
are expected to be centred around zero and their \ac{sMAD} values to remain
below specified thresholds.  The rRMS requirement therefore provides a combined
measure of accuracy and precision: it accounts for both systematic offsets from
the expected values, reflected in the median, and random scatter, quantified by
the \ac{sMAD}.  Unlike a measure based solely on precision, such as the
standard deviation or \ac{sMAD}, the rRMS also captures potential systematic
errors.  Nevertheless, to gain a deeper understanding of the origin of
potential errors, it is important to monitor and consider the median and
\ac{sMAD} individually, alongside the rRMS.

\begin{figure}
  \centering
  \includegraphics[width=0.8\linewidth]{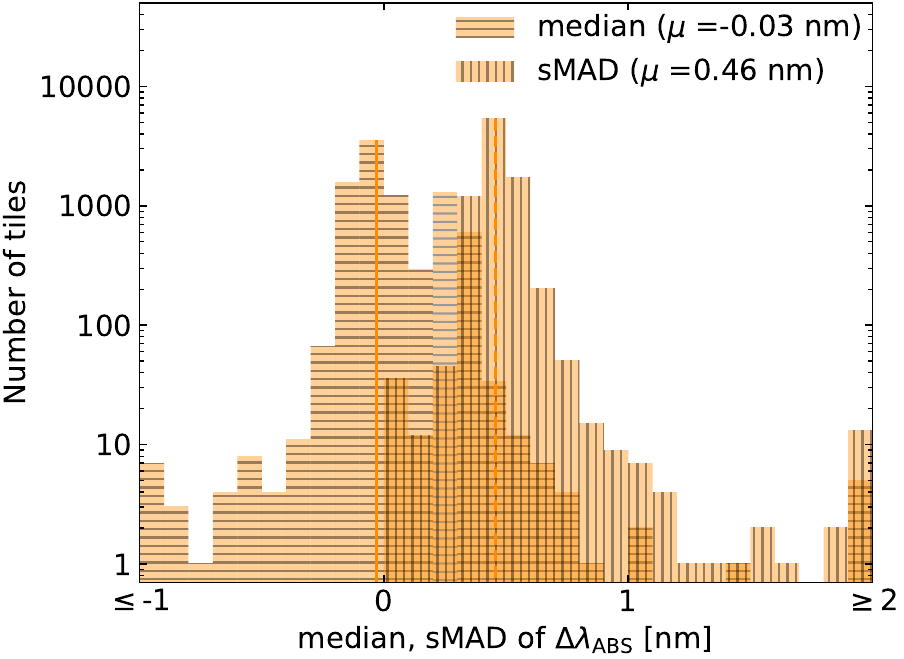}
  \includegraphics[width=0.8\linewidth]{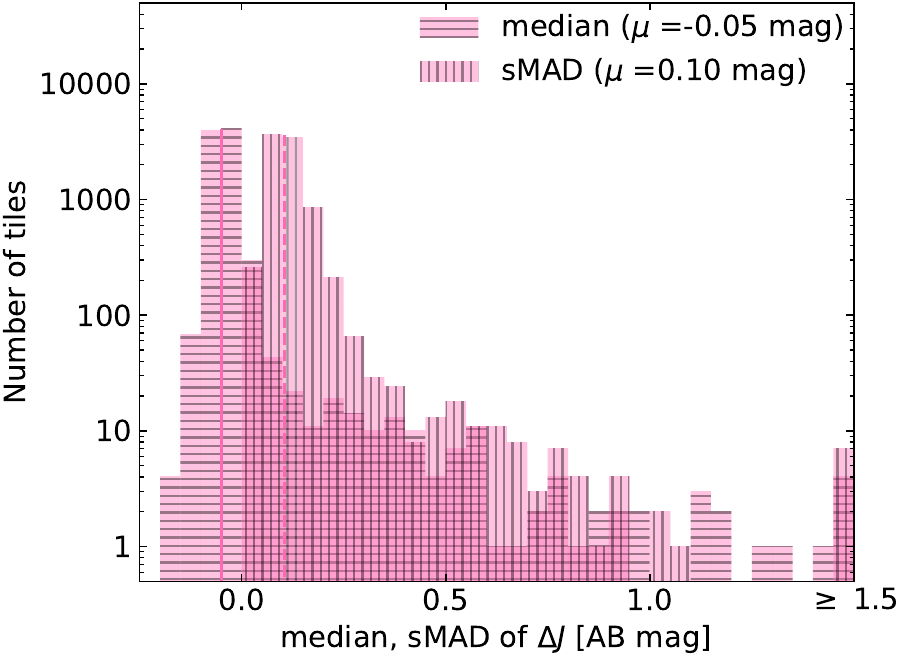}
  \caption{\emph{Top}: Distribution of the median (horizontal hatches) and
    \ac{sMAD} (vertical hatches) used to compute the
    $\rRMS(\Delta \lambda_{\text{ABS}})$ for the wide survey tiles shown in
    Fig.~\ref{fig:dqc_wavecal_hist}.  \emph{Bottom}: Same as above but for the
    $\rRMS(\Delta J)$ shown in Fig.~\ref{fig:dqc_fluxcal_hist}.}
  \label{fig:dqc_rRMS}
\end{figure}

As an example, Fig.~\ref{fig:dqc_rRMS} shows the distributions of the median
and \ac{sMAD} for $\Delta\lambda_{\text{ABS}}$ and $\Delta J$
across the \ac{EWS} tiles.  These quantities are used to compute the rRMS
values shown in Figs.~\ref{fig:dqc_wavecal_hist}
and~\ref{fig:dqc_fluxcal_hist}, respectively, following Eq.~\ref{eq:rRMS}.  In
both cases, the distributions of the median are centred around zero, although
that of $\Delta\lambda_{\text{ABS}}$ shows a secondary peak at approximately
\SI{0.3}{nm}, which we traced to tiles in the northern hemisphere, and whose
origin is still being investigated.  This offset contributes to slightly higher
rRMS values in the northern tiles, as shown in Fig.~\ref{fig:dqc_Abs_skymap}.
No similar feature is observed for $\Delta J$, although both the
median and \ac{sMAD} distributions show a comparable number of outliers.

  \begin{acronym}
    \acro{DQC}{data quality control} %
    \acro{DR1}{Data Release~1}
    \acro{EDS}{Euclid Deep Survey} %
    \acro{EWS}{Euclid Wide Survey} %
    \acro{FoV}{field of view} %
    \acro{FP}{focal plane} %
    \acro{GWA}{grism-wheel assembly} %
    \acro{LSF}{line-spread function} %
    \acro{PDF}{probability density function} %
    \acro{PE}{processing element} %
    \acro{PF}{processing function} %
    \acro{PSF}{point-spread function} %
    \acro{QE}{quantum efficiency} %
    \acro{QF}{quality factor} %
    \acro{sMAD}{normally-scaled median absolute deviation} %
    \acro{RMS}{root mean square} %
    \acro{ROS}{reference observing sequence} %
    \acro{SAS}{science archive system} %
    \acro{S/N}{signal-to-noise ratio} %
    \acro{WCS}{world coordinate system} %
  \end{acronym}
\end{appendix}

\label{LastPage}
\end{document}

%% file: authors.tex


\author{Euclid Collaboration: M.~Scodeggio\orcid{0000-0002-2282-5850} \thanks{\email{marco.scodeggio@inaf.it}}\inst{\ref{aff1}}
\and Y.~Copin\orcid{0000-0002-5317-7518}\inst{\ref{aff2}}
\and C.~Mancini\orcid{0000-0002-4297-0561}\inst{\ref{aff1}}
\and D.~Tavagnacco\orcid{0000-0001-7475-9894}\inst{\ref{aff3}}
\and M.~Fumana\orcid{0000-0001-6787-5950}\inst{\ref{aff1}}
\and A.~Carle\inst{\ref{aff2}}
\and P.~N.~Appleton\orcid{0000-0002-7607-8766}\inst{\ref{aff4}}
\and S.~Hemmati\orcid{0000-0003-2226-5395}\inst{\ref{aff4}}
\and J.~Jacobson\inst{\ref{aff4}}
\and A.~Alavi\orcid{0000-0002-8630-6435}\inst{\ref{aff4}}
\and D.~C.~Masters\orcid{0000-0001-5382-6138}\inst{\ref{aff5}}
\and N.~R.~Stickley\orcid{0000-0003-0987-5738}\inst{\ref{aff6}}
\and I.~Das\orcid{0009-0007-7088-2044}\inst{\ref{aff4}}
\and G.~Herzog\orcid{0000-0001-5909-4054}\inst{\ref{aff1}}
\and A.~L.~Faisst\orcid{0000-0002-9382-9832}\inst{\ref{aff4}}
\and H.~I.~Teplitz\orcid{0000-0002-7064-5424}\inst{\ref{aff5}}
\and C.~Scarlata\orcid{0000-0002-9136-8876}\inst{\ref{aff7}}
\and V.~Le~Brun\orcid{0000-0002-5027-1939}\inst{\ref{aff8}}
\and R.~Chary\orcid{0000-0001-7583-0621}\inst{\ref{aff5},\ref{aff9}}
\and S.~Conseil\orcid{0000-0002-3657-4191}\inst{\ref{aff10},\ref{aff2}}
\and P.~Casenove\orcid{0009-0006-6736-1670}\inst{\ref{aff11}}
\and M.~Frailis\orcid{0000-0002-7400-2135}\inst{\ref{aff3}}
\and B.~Altieri\orcid{0000-0003-3936-0284}\inst{\ref{aff12}}
\and S.~Andreon\orcid{0000-0002-2041-8784}\inst{\ref{aff13}}
\and N.~Auricchio\orcid{0000-0003-4444-8651}\inst{\ref{aff14}}
\and H.~Aussel\orcid{0000-0002-1371-5705}\inst{\ref{aff15}}
\and C.~Baccigalupi\orcid{0000-0002-8211-1630}\inst{\ref{aff16},\ref{aff3},\ref{aff17},\ref{aff18}}
\and M.~Baldi\orcid{0000-0003-4145-1943}\inst{\ref{aff19},\ref{aff14},\ref{aff20}}
\and A.~Balestra\orcid{0000-0002-6967-261X}\inst{\ref{aff21}}
\and S.~Bardelli\orcid{0000-0002-8900-0298}\inst{\ref{aff14}}
\and A.~Basset\orcid{0009-0001-5490-3139}\inst{\ref{aff11}}
\and P.~Battaglia\orcid{0000-0002-7337-5909}\inst{\ref{aff14}}
\and A.~N.~Belikov\inst{\ref{aff22},\ref{aff23}}
\and A.~Biviano\orcid{0000-0002-0857-0732}\inst{\ref{aff3},\ref{aff16}}
\and E.~Branchini\orcid{0000-0002-0808-6908}\inst{\ref{aff24},\ref{aff25},\ref{aff13}}
\and M.~Brescia\orcid{0000-0001-9506-5680}\inst{\ref{aff26},\ref{aff27}}
\and J.~Brinchmann\orcid{0000-0003-4359-8797}\inst{\ref{aff28},\ref{aff29},\ref{aff30}}
\and S.~Camera\orcid{0000-0003-3399-3574}\inst{\ref{aff31},\ref{aff32},\ref{aff33}}
\and G.~Ca\~nas-Herrera\orcid{0000-0003-2796-2149}\inst{\ref{aff34}}
\and V.~Capobianco\orcid{0000-0002-3309-7692}\inst{\ref{aff33}}
\and C.~Carbone\orcid{0000-0003-0125-3563}\inst{\ref{aff1}}
\and J.~Carretero\orcid{0000-0002-3130-0204}\inst{\ref{aff35},\ref{aff36}}
\and F.~J.~Castander\orcid{0000-0001-7316-4573}\inst{\ref{aff37},\ref{aff38}}
\and M.~Castellano\orcid{0000-0001-9875-8263}\inst{\ref{aff39}}
\and G.~Castignani\orcid{0000-0001-6831-0687}\inst{\ref{aff14}}
\and S.~Cavuoti\orcid{0000-0002-3787-4196}\inst{\ref{aff27},\ref{aff40}}
\and P.-Y.~Chabaud\orcid{0009-0002-7741-4722}\inst{\ref{aff8}}
\and K.~C.~Chambers\orcid{0000-0001-6965-7789}\inst{\ref{aff41}}
\and A.~Cimatti\inst{\ref{aff42}}
\and C.~Colodro-Conde\inst{\ref{aff43}}
\and G.~Congedo\orcid{0000-0003-2508-0046}\inst{\ref{aff44}}
\and C.~J.~Conselice\orcid{0000-0003-1949-7638}\inst{\ref{aff45}}
\and L.~Conversi\orcid{0000-0002-6710-8476}\inst{\ref{aff46},\ref{aff12}}
\and A.~Costille\inst{\ref{aff8}}
\and F.~Courbin\orcid{0000-0003-0758-6510}\inst{\ref{aff47},\ref{aff48},\ref{aff49}}
\and H.~M.~Courtois\orcid{0000-0003-0509-1776}\inst{\ref{aff50}}
\and M.~Cropper\orcid{0000-0003-4571-9468}\inst{\ref{aff51}}
\and A.~Da~Silva\orcid{0000-0002-6385-1609}\inst{\ref{aff52},\ref{aff53}}
\and R.~da~Silva\orcid{0000-0003-4788-677X}\inst{\ref{aff39},\ref{aff54}}
\and H.~Degaudenzi\orcid{0000-0002-5887-6799}\inst{\ref{aff55}}
\and G.~De~Lucia\orcid{0000-0002-6220-9104}\inst{\ref{aff3}}
\and H.~Dole\orcid{0000-0002-9767-3839}\inst{\ref{aff56},\ref{aff57}}
\and F.~Dubath\orcid{0000-0002-6533-2810}\inst{\ref{aff55}}
\and X.~Dupac\inst{\ref{aff12}}
\and A.~Ealet\orcid{0000-0003-3070-014X}\inst{\ref{aff2}}
\and S.~Escoffier\orcid{0000-0002-2847-7498}\inst{\ref{aff58}}
\and M.~Fabricius\orcid{0000-0002-7025-6058}\inst{\ref{aff59},\ref{aff60}}
\and M.~Farina\orcid{0000-0002-3089-7846}\inst{\ref{aff61}}
\and R.~Farinelli\inst{\ref{aff14}}
\and F.~Faustini\orcid{0000-0001-6274-5145}\inst{\ref{aff39}}
\and S.~Ferriol\inst{\ref{aff2}}
\and F.~Finelli\orcid{0000-0002-6694-3269}\inst{\ref{aff14},\ref{aff62}}
\and S.~Fotopoulou\orcid{0000-0002-9686-254X}\inst{\ref{aff63}}
\and N.~Fourmanoit\orcid{0009-0005-6816-6925}\inst{\ref{aff58}}
\and E.~Franceschi\orcid{0000-0002-0585-6591}\inst{\ref{aff14}}
\and P.~Franzetti\inst{\ref{aff1}}
\and L.~Gabarra\orcid{0000-0002-8486-8856}\inst{\ref{aff64}}
\and S.~Galeotta\orcid{0000-0002-3748-5115}\inst{\ref{aff3}}
\and K.~George\orcid{0000-0002-1734-8455}\inst{\ref{aff65}}
\and W.~Gillard\orcid{0000-0003-4744-9748}\inst{\ref{aff58}}
\and C.~Giocoli\orcid{0000-0002-9590-7961}\inst{\ref{aff14},\ref{aff20}}
\and J.~Gracia-Carpio\orcid{0000-0003-4689-3134}\inst{\ref{aff59}}
\and B.~R.~Granett\orcid{0000-0003-2694-9284}\inst{\ref{aff13}}
\and A.~Grazian\orcid{0000-0002-5688-0663}\inst{\ref{aff21}}
\and F.~Grupp\inst{\ref{aff59},\ref{aff60}}
\and L.~Guzzo\orcid{0000-0001-8264-5192}\inst{\ref{aff66},\ref{aff13},\ref{aff67}}
\and W.~G.~Hartley\orcid{0000-0002-4563-5101}\inst{\ref{aff55}}
\and S.~V.~H.~Haugan\orcid{0000-0001-9648-7260}\inst{\ref{aff68}}
\and H.~Hoekstra\orcid{0000-0002-0641-3231}\inst{\ref{aff34}}
\and W.~Holmes\orcid{0009-0007-8554-4646}\inst{\ref{aff69}}
\and I.~M.~Hook\orcid{0000-0002-2960-978X}\inst{\ref{aff70}}
\and F.~Hormuth\inst{\ref{aff71}}
\and A.~Hornstrup\orcid{0000-0002-3363-0936}\inst{\ref{aff72},\ref{aff73}}
\and K.~Jahnke\orcid{0000-0003-3804-2137}\inst{\ref{aff74}}
\and M.~Jhabvala\inst{\ref{aff75}}
\and S.~Kermiche\orcid{0000-0002-0302-5735}\inst{\ref{aff58}}
\and A.~Kiessling\orcid{0000-0002-2590-1273}\inst{\ref{aff69}}
\and R.~Kohley\inst{\ref{aff12}}
\and B.~Kubik\orcid{0009-0006-5823-4880}\inst{\ref{aff2}}
\and M.~K\"ummel\orcid{0000-0003-2791-2117}\inst{\ref{aff60}}
\and M.~Kunz\orcid{0000-0002-3052-7394}\inst{\ref{aff76}}
\and H.~Kurki-Suonio\orcid{0000-0002-4618-3063}\inst{\ref{aff77},\ref{aff78}}
\and A.~M.~C.~Le~Brun\orcid{0000-0002-0936-4594}\inst{\ref{aff79}}
\and D.~Le~Mignant\orcid{0000-0002-5339-5515}\inst{\ref{aff8}}
\and P.~Liebing\orcid{0009-0005-8043-7150}\inst{\ref{aff51}}
\and S.~Ligori\orcid{0000-0003-4172-4606}\inst{\ref{aff33}}
\and P.~B.~Lilje\orcid{0000-0003-4324-7794}\inst{\ref{aff68}}
\and V.~Lindholm\orcid{0000-0003-2317-5471}\inst{\ref{aff77},\ref{aff78}}
\and I.~Lloro\orcid{0000-0001-5966-1434}\inst{\ref{aff80}}
\and M.~Magliocchetti\orcid{0000-0001-9158-4838}\inst{\ref{aff61}}
\and G.~Mainetti\orcid{0000-0003-2384-2377}\inst{\ref{aff81}}
\and O.~Mansutti\orcid{0000-0001-5758-4658}\inst{\ref{aff3}}
\and S.~Marcin\inst{\ref{aff82}}
\and O.~Marggraf\orcid{0000-0001-7242-3852}\inst{\ref{aff83}}
\and K.~Markovic\orcid{0000-0001-6764-073X}\inst{\ref{aff69}}
\and M.~Martinelli\orcid{0000-0002-6943-7732}\inst{\ref{aff39},\ref{aff84}}
\and N.~Martinet\orcid{0000-0003-2786-7790}\inst{\ref{aff8}}
\and F.~Marulli\orcid{0000-0002-8850-0303}\inst{\ref{aff85},\ref{aff14},\ref{aff20}}
\and R.~J.~Massey\orcid{0000-0002-6085-3780}\inst{\ref{aff86}}
\and N.~Mauri\orcid{0000-0001-8196-1548}\inst{\ref{aff42},\ref{aff20}}
\and S.~Maurogordato\inst{\ref{aff87}}
\and C.~J.~R.~McPartland\orcid{0000-0003-0639-025X}\inst{\ref{aff73},\ref{aff88}}
\and E.~Medinaceli\orcid{0000-0002-4040-7783}\inst{\ref{aff14}}
\and S.~Mei\orcid{0000-0002-2849-559X}\inst{\ref{aff89},\ref{aff90}}
\and M.~Meneghetti\orcid{0000-0003-1225-7084}\inst{\ref{aff14},\ref{aff20}}
\and E.~Merlin\orcid{0000-0001-6870-8900}\inst{\ref{aff21}}
\and G.~Meylan\orcid{0000-0001-6503-0209}\inst{\ref{aff91}}
\and P.~Monaco\orcid{0000-0003-2083-7564}\inst{\ref{aff92},\ref{aff3},\ref{aff17},\ref{aff16}}
\and A.~Mora\orcid{0000-0002-1922-8529}\inst{\ref{aff93}}
\and M.~Moresco\orcid{0000-0002-7616-7136}\inst{\ref{aff85},\ref{aff14}}
\and C.~Moretti\orcid{0000-0003-3314-8936}\inst{\ref{aff3},\ref{aff16},\ref{aff17}}
\and L.~Moscardini\orcid{0000-0002-3473-6716}\inst{\ref{aff85},\ref{aff14},\ref{aff20}}
\and C.~Neissner\orcid{0000-0001-8524-4968}\inst{\ref{aff94},\ref{aff36}}
\and R.~C.~Nichol\orcid{0000-0003-0939-6518}\inst{\ref{aff95}}
\and S.-M.~Niemi\orcid{0009-0005-0247-0086}\inst{\ref{aff96}}
\and C.~Padilla\orcid{0000-0001-7951-0166}\inst{\ref{aff94}}
\and S.~Paltani\orcid{0000-0002-8108-9179}\inst{\ref{aff55}}
\and F.~Pasian\orcid{0000-0002-4869-3227}\inst{\ref{aff3}}
\and J.~A.~Peacock\orcid{0000-0002-1168-8299}\inst{\ref{aff44}}
\and W.~J.~Percival\orcid{0000-0002-0644-5727}\inst{\ref{aff97},\ref{aff98},\ref{aff99}}
\and V.~Pettorino\orcid{0000-0002-4203-9320}\inst{\ref{aff96}}
\and G.~Polenta\orcid{0000-0003-4067-9196}\inst{\ref{aff54}}
\and M.~Poncet\inst{\ref{aff11}}
\and L.~A.~Popa\inst{\ref{aff100}}
\and L.~Pozzetti\orcid{0000-0001-7085-0412}\inst{\ref{aff14}}
\and F.~Raison\orcid{0000-0002-7819-6918}\inst{\ref{aff59}}
\and A.~Renzi\orcid{0000-0001-9856-1970}\inst{\ref{aff101},\ref{aff102},\ref{aff14}}
\and J.~Rhodes\orcid{0000-0002-4485-8549}\inst{\ref{aff69}}
\and G.~Riccio\inst{\ref{aff27}}
\and I.~Risso\orcid{0000-0003-2525-7761}\inst{\ref{aff24},\ref{aff25},\ref{aff13}}
\and F.~Rizzo\orcid{0000-0002-9407-585X}\inst{\ref{aff3}}
\and E.~Romelli\orcid{0000-0003-3069-9222}\inst{\ref{aff3}}
\and M.~Roncarelli\orcid{0000-0001-9587-7822}\inst{\ref{aff14}}
\and B.~Rusholme\orcid{0000-0001-7648-4142}\inst{\ref{aff4}}
\and R.~Saglia\orcid{0000-0003-0378-7032}\inst{\ref{aff60},\ref{aff59}}
\and Z.~Sakr\orcid{0000-0002-4823-3757}\inst{\ref{aff103},\ref{aff104},\ref{aff105}}
\and A.~G.~S\'anchez\orcid{0000-0003-1198-831X}\inst{\ref{aff59}}
\and D.~Sapone\orcid{0000-0001-7089-4503}\inst{\ref{aff106}}
\and B.~Sartoris\orcid{0000-0003-1337-5269}\inst{\ref{aff87}}
\and M.~Schirmer\orcid{0000-0003-2568-9994}\inst{\ref{aff74}}
\and P.~Schneider\orcid{0000-0001-8561-2679}\inst{\ref{aff83}}
\and A.~Secroun\orcid{0000-0003-0505-3710}\inst{\ref{aff58}}
\and E.~Sefusatti\orcid{0000-0003-0473-1567}\inst{\ref{aff3},\ref{aff16},\ref{aff17}}
\and M.~Seiffert\orcid{0000-0002-7536-9393}\inst{\ref{aff69}}
\and E.~Sihvola\orcid{0000-0003-1804-7715}\inst{\ref{aff77},\ref{aff78}}
\and C.~Sirignano\orcid{0000-0002-0995-7146}\inst{\ref{aff101},\ref{aff102}}
\and G.~Sirri\orcid{0000-0003-2626-2853}\inst{\ref{aff20}}
\and L.~Stanco\orcid{0000-0002-9706-5104}\inst{\ref{aff102}}
\and P.~Tallada-Cresp\'{i}\orcid{0000-0002-1336-8328}\inst{\ref{aff35},\ref{aff36}}
\and A.~N.~Taylor\inst{\ref{aff44}}
\and I.~Tereno\orcid{0000-0002-4537-6218}\inst{\ref{aff52},\ref{aff53}}
\and S.~Toft\orcid{0000-0003-3631-7176}\inst{\ref{aff73},\ref{aff88}}
\and R.~Toledo-Moreo\orcid{0000-0002-2997-4859}\inst{\ref{aff107}}
\and F.~Torradeflot\orcid{0000-0003-1160-1517}\inst{\ref{aff36},\ref{aff35}}
\and A.~Tsyganov\inst{\ref{aff108}}
\and I.~Tutusaus\orcid{0000-0002-3199-0399}\inst{\ref{aff37},\ref{aff38},\ref{aff104}}
\and J.~Valiviita\orcid{0000-0001-6225-3693}\inst{\ref{aff77},\ref{aff78}}
\and T.~Vassallo\orcid{0000-0001-6512-6358}\inst{\ref{aff3},\ref{aff65}}
\and A.~Veropalumbo\orcid{0000-0003-2387-1194}\inst{\ref{aff13},\ref{aff25},\ref{aff24}}
\and D.~Vibert\orcid{0009-0008-0607-631X}\inst{\ref{aff8}}
\and Y.~Wang\orcid{0000-0002-4749-2984}\inst{\ref{aff4}}
\and J.~Weller\orcid{0000-0002-8282-2010}\inst{\ref{aff60},\ref{aff59}}
\and A.~Zacchei\orcid{0000-0003-0396-1192}\inst{\ref{aff3},\ref{aff16}}
\and G.~Zamorani\orcid{0000-0002-2318-301X}\inst{\ref{aff14}}
\and F.~M.~Zerbi\orcid{0000-0002-9996-973X}\inst{\ref{aff13}}
\and I.~A.~Zinchenko\orcid{0000-0002-2944-2449}\inst{\ref{aff109}}
\and E.~Zucca\orcid{0000-0002-5845-8132}\inst{\ref{aff14}}
\and V.~Allevato\orcid{0000-0001-7232-5152}\inst{\ref{aff27}}
\and I.~T.~Andika\orcid{0000-0001-6102-9526}\inst{\ref{aff60}}
\and M.~Ballardini\orcid{0000-0003-4481-3559}\inst{\ref{aff110},\ref{aff111},\ref{aff14}}
\and P.~Bergamini\orcid{0000-0003-1383-9414}\inst{\ref{aff14}}
\and S.~Borgani\orcid{0000-0001-6151-6439}\inst{\ref{aff92},\ref{aff16},\ref{aff3},\ref{aff17},\ref{aff112}}
\and E.~Bozzo\orcid{0000-0002-8201-1525}\inst{\ref{aff55}}
\and C.~Burigana\orcid{0000-0002-3005-5796}\inst{\ref{aff113},\ref{aff62}}
\and R.~Cabanac\orcid{0000-0001-6679-2600}\inst{\ref{aff104}}
\and M.~Calabrese\orcid{0000-0002-2637-2422}\inst{\ref{aff114},\ref{aff1}}
\and A.~Cappi\inst{\ref{aff87},\ref{aff14}}
\and F.~Caro\orcid{0009-0003-1053-0507}\inst{\ref{aff39}}
\and T.~Castro\orcid{0000-0002-6292-3228}\inst{\ref{aff115},\ref{aff3},\ref{aff16}}
\and G.~Daste\inst{\ref{aff8}}
\and D.~Di~Ferdinando\inst{\ref{aff20}}
\and J.~A.~Escartin~Vigo\inst{\ref{aff59}}
\and G.~Fabbian\orcid{0000-0002-3255-4695}\inst{\ref{aff56}}
\and J.~Garc\'ia-Bellido\orcid{0000-0002-9370-8360}\inst{\ref{aff103}}
\and T.~Gasparetto\orcid{0000-0002-7913-4866}\inst{\ref{aff39}}
\and A.~Gregorio\orcid{0000-0003-4028-8785}\inst{\ref{aff92},\ref{aff3},\ref{aff17}}
\and C.~M.~Gutierrez\orcid{0000-0001-7854-783X}\inst{\ref{aff43},\ref{aff116}}
\and A.~Hall\orcid{0000-0002-3139-8651}\inst{\ref{aff44}}
\and Y.~Kang\orcid{0009-0000-8588-7250}\inst{\ref{aff117}}
\and A.~Loureiro\orcid{0000-0002-4371-0876}\inst{\ref{aff118},\ref{aff119}}
\and J.~F.~Macias-Perez\orcid{0000-0002-5385-2763}\inst{\ref{aff120}}
\and R.~Maoli\orcid{0000-0002-6065-3025}\inst{\ref{aff121},\ref{aff39}}
\and R.~B.~Metcalf\orcid{0000-0003-3167-2574}\inst{\ref{aff85},\ref{aff14}}
\and S.~Nadathur\orcid{0000-0001-9070-3102}\inst{\ref{aff122}}
\and L.~Patrizii\inst{\ref{aff20}}
\and M.~P\"ontinen\orcid{0000-0001-5442-2530}\inst{\ref{aff77}}
\and E.~Sarpa\orcid{0000-0002-1256-655X}\inst{\ref{aff3}}
\and V.~Scottez\orcid{0009-0008-3864-940X}\inst{\ref{aff123},\ref{aff124}}
\and M.~Sereno\orcid{0000-0003-0302-0325}\inst{\ref{aff14},\ref{aff20}}
\and K.~Tanidis\orcid{0000-0001-9843-5130}\inst{\ref{aff125}}
\and M.~Tenti\orcid{0000-0002-4254-5901}\inst{\ref{aff20}}
\and A.~Troja\orcid{0000-0003-0239-4595}\inst{\ref{aff3}}
\and M.~Tucci\inst{\ref{aff55}}
\and M.~Viel\orcid{0000-0002-2642-5707}\inst{\ref{aff16},\ref{aff3},\ref{aff18},\ref{aff17},\ref{aff112}}
\and M.~Wiesmann\orcid{0009-0000-8199-5860}\inst{\ref{aff68}}
\and Abdurro'uf\orcid{0000-0002-5258-8761}\inst{\ref{aff126}}
\and J.~A.~Acevedo~Barroso\orcid{0000-0002-9654-1711}\inst{\ref{aff69}}
\and Y.~Akrami\orcid{0000-0002-2407-7956}\inst{\ref{aff103},\ref{aff127}}
\and G.~Alguero\inst{\ref{aff120}}
\and G.~Angora\orcid{0000-0002-0316-6562}\inst{\ref{aff27},\ref{aff110}}
\and S.~Anselmi\orcid{0000-0002-3579-9583}\inst{\ref{aff102},\ref{aff101},\ref{aff128}}
\and M.~Archidiacono\orcid{0000-0003-4952-9012}\inst{\ref{aff66},\ref{aff67}}
\and G.~Aric\`o\orcid{0000-0002-2802-2928}\inst{\ref{aff20}}
\and F.~Atrio-Barandela\orcid{0000-0002-2130-2513}\inst{\ref{aff129}}
\and M.~Aubert\orcid{0009-0002-7667-8814}\inst{\ref{aff2}}
\and M.~Baes\orcid{0000-0002-3930-2757}\inst{\ref{aff130}}
\and N.~Bartolo\inst{\ref{aff101},\ref{aff102},\ref{aff21}}
\and L.~Bazzanini\orcid{0000-0003-0727-0137}\inst{\ref{aff110},\ref{aff14}}
\and J.~R.~Bermejo-Climent\inst{\ref{aff131},\ref{aff132}}
\and D.~Bertacca\orcid{0000-0002-2490-7139}\inst{\ref{aff101},\ref{aff21},\ref{aff102}}
\and M.~Bethermin\orcid{0000-0002-3915-2015}\inst{\ref{aff133}}
\and F.~Beutler\orcid{0000-0003-0467-5438}\inst{\ref{aff44}}
\and A.~Blanchard\orcid{0000-0001-8555-9003}\inst{\ref{aff104}}
\and M.~Bonici\orcid{0000-0002-8430-126X}\inst{\ref{aff97},\ref{aff1}}
\and F.~Bouch\`e\orcid{0000-0002-4663-1786}\inst{\ref{aff134},\ref{aff40}}
\and M.~L.~Brown\orcid{0000-0002-0370-8077}\inst{\ref{aff45}}
\and S.~Bruton\orcid{0000-0002-6503-5218}\inst{\ref{aff6}}
\and A.~Calabro\orcid{0000-0003-2536-1614}\inst{\ref{aff39}}
\and B.~Camacho~Quevedo\orcid{0000-0002-8789-4232}\inst{\ref{aff16},\ref{aff18},\ref{aff3}}
\and P.~Carrilho\orcid{0000-0003-1339-0194}\inst{\ref{aff135}}
\and C.~S.~Carvalho\inst{\ref{aff136}}
\and N.~Chartab\orcid{0000-0003-3691-937X}\inst{\ref{aff4}}
\and F.~Cogato\orcid{0000-0003-4632-6113}\inst{\ref{aff14}}
\and T.~E.~Collett\orcid{0000-0001-5564-3140}\inst{\ref{aff122}}
\and P.~Corcho-Caballero\orcid{0000-0001-6327-7080}\inst{\ref{aff22}}
\and M.~Correnti\orcid{0000-0001-6464-3257}\inst{\ref{aff39},\ref{aff54}}
\and B.~Csizi\orcid{0000-0003-3227-6581}\inst{\ref{aff117}}
\and O.~Cucciati\orcid{0000-0002-9336-7551}\inst{\ref{aff14}}
\and S.~Davini\orcid{0000-0003-3269-1718}\inst{\ref{aff25}}
\and T.~de~Boer\orcid{0000-0001-5486-2747}\inst{\ref{aff41}}
\and G.~Desprez\orcid{0000-0001-8325-1742}\inst{\ref{aff22}}
\and A.~D\'iaz-S\'anchez\orcid{0000-0003-0748-4768}\inst{\ref{aff137}}
\and S.~Di~Domizio\orcid{0000-0003-2863-5895}\inst{\ref{aff24},\ref{aff25}}
\and J.~M.~Diego\orcid{0000-0001-9065-3926}\inst{\ref{aff138}}
\and P.-A.~Duc\orcid{0000-0003-3343-6284}\inst{\ref{aff133}}
\and F.~Dufresne\orcid{0009-0009-0580-7886}\inst{\ref{aff8}}
\and V.~Duret\orcid{0009-0009-0383-4960}\inst{\ref{aff139}}
\and A.~Eggemeier\orcid{0000-0002-1841-8910}\inst{\ref{aff83}}
\and M.~Y.~Elkhashab\orcid{0000-0001-9306-2603}\inst{\ref{aff3},\ref{aff17},\ref{aff92},\ref{aff16}}
\and A.~Enia\orcid{0000-0002-0200-2857}\inst{\ref{aff140},\ref{aff14}}
\and Y.~Fang\orcid{0000-0002-0334-6950}\inst{\ref{aff60}}
\and A.~Farina\orcid{0009-0000-3420-929X}\inst{\ref{aff13},\ref{aff25}}
\and A.~M.~N.~Ferguson\orcid{0000-0001-7934-1278}\inst{\ref{aff44}}
\and A.~Finoguenov\orcid{0000-0002-4606-5403}\inst{\ref{aff77}}
\and A.~Fontana\orcid{0000-0003-3820-2823}\inst{\ref{aff39}}
\and A.~Franco\orcid{0000-0002-4761-366X}\inst{\ref{aff141},\ref{aff142},\ref{aff143}}
\and N.~Frusciante\orcid{0000-0002-7375-1230}\inst{\ref{aff144},\ref{aff145}}
\and A.~Fumagalli\orcid{0009-0004-0300-2535}\inst{\ref{aff3}}
\and Y.~Fu\orcid{0000-0002-0759-0504}\inst{\ref{aff34},\ref{aff22}}
\and K.~Ganga\orcid{0000-0001-8159-8208}\inst{\ref{aff89}}
\and E.~Gaztanaga\orcid{0000-0001-9632-0815}\inst{\ref{aff37},\ref{aff38},\ref{aff122}}
\and Z.~Ghaffari\orcid{0000-0002-6467-8078}\inst{\ref{aff3},\ref{aff16}}
\and F.~Giacomini\orcid{0000-0002-3129-2814}\inst{\ref{aff20}}
\and F.~Gianotti\orcid{0000-0003-4666-119X}\inst{\ref{aff14}}
\and G.~Gozaliasl\orcid{0000-0002-0236-919X}\inst{\ref{aff146},\ref{aff77}}
\and A.~Gruppuso\orcid{0000-0001-9272-5292}\inst{\ref{aff14},\ref{aff20}}
\and M.~Guidi\orcid{0000-0001-9408-1101}\inst{\ref{aff19},\ref{aff14}}
\and C.~Hern\'andez-Monteagudo\orcid{0000-0001-5471-9166}\inst{\ref{aff116},\ref{aff43}}
\and T.~Heuberger\orcid{0009-0009-3474-8467}\inst{\ref{aff82}}
\and H.~Hildebrandt\orcid{0000-0002-9814-3338}\inst{\ref{aff147}}
\and J.~Hjorth\orcid{0000-0002-4571-2306}\inst{\ref{aff148}}
\and S.~Hosseini\inst{\ref{aff104}}
\and L.~K.~Hunt\orcid{0000-0001-9162-2371}\inst{\ref{aff149}}
\and M.~Jauzac\orcid{0000-0003-1974-8732}\inst{\ref{aff150},\ref{aff86},\ref{aff151},\ref{aff152},\ref{aff104}}
\and J.~J.~E.~Kajava\orcid{0000-0002-3010-8333}\inst{\ref{aff153},\ref{aff154},\ref{aff155}}
\and D.~Karagiannis\orcid{0000-0002-4927-0816}\inst{\ref{aff156},\ref{aff110},\ref{aff157}}
\and J.~Kim\orcid{0000-0003-2776-2761}\inst{\ref{aff64}}
\and C.~C.~Kirkpatrick\inst{\ref{aff158}}
\and A.~Kov\'acs\orcid{0000-0002-5825-579X}\inst{\ref{aff132},\ref{aff131}}
\and I.~Kova{\v{c}}i{\'{c}}\orcid{0000-0001-6751-3263}\inst{\ref{aff130}}
\and K.~Koyama\orcid{0000-0001-6727-6915}\inst{\ref{aff122}}
\and S.~Kruk\orcid{0000-0001-8010-8879}\inst{\ref{aff12}}
\and M.~C.~Lam\orcid{0000-0002-9347-2298}\inst{\ref{aff44}}
\and S.~Lee\orcid{0000-0002-8289-740X}\inst{\ref{aff159},\ref{aff69}}
\and J.~Le~Graet\orcid{0000-0001-6523-7971}\inst{\ref{aff58}}
\and M.~D.~Lepinzan\orcid{0000-0003-1287-9801}\inst{\ref{aff3}}
\and J.~Lesgourgues\orcid{0000-0001-7627-353X}\inst{\ref{aff160}}
\and T.~I.~Liaudat\orcid{0000-0002-9104-314X}\inst{\ref{aff161}}
\and L.~Linke\orcid{0000-0002-2622-8113}\inst{\ref{aff117}}
\and X.~Lopez~Lopez\orcid{0009-0008-5194-5908}\inst{\ref{aff14}}
\and F.~Mannucci\orcid{0000-0002-4803-2381}\inst{\ref{aff149}}
\and M.~Marinucci\orcid{0000-0003-1159-3756}\inst{\ref{aff162}}
\and F.~R.~Marleau\orcid{0000-0002-1442-2947}\inst{\ref{aff117}}
\and C.~J.~A.~P.~Martins\orcid{0000-0002-4886-9261}\inst{\ref{aff163},\ref{aff29}}
\and M.~Migliaccio\inst{\ref{aff164},\ref{aff165}}
\and M.~Miluzio\inst{\ref{aff12},\ref{aff166}}
\and G.~Morgante\inst{\ref{aff14}}
\and K.~Naidoo\orcid{0000-0002-9182-1802}\inst{\ref{aff122},\ref{aff74}}
\and A.~Navarro-Alsina\orcid{0000-0002-3173-2592}\inst{\ref{aff83}}
\and S.~Nesseris\orcid{0000-0002-0567-0324}\inst{\ref{aff103}}
\and L.~Nicastro\orcid{0000-0001-8534-6788}\inst{\ref{aff14}}
\and F.~Oppizzi\orcid{0000-0003-3904-8370}\inst{\ref{aff25},\ref{aff102},\ref{aff101}}
\and F.~Pace\orcid{0000-0001-8039-0480}\inst{\ref{aff31},\ref{aff32},\ref{aff33},\ref{aff53}}
\and M.~J.~Page\orcid{0000-0002-6689-6271}\inst{\ref{aff51}}
\and E.~Palazzi\orcid{0000-0002-8691-7666}\inst{\ref{aff14}}
\and D.~Paoletti\orcid{0000-0003-4761-6147}\inst{\ref{aff14},\ref{aff62}}
\and F.~Passalacqua\orcid{0000-0002-8606-4093}\inst{\ref{aff102}}
\and K.~Paterson\orcid{0000-0001-8340-3486}\inst{\ref{aff74}}
\and C.~Pattison\orcid{0000-0003-3272-2617}\inst{\ref{aff122}}
\and A.~Pisani\orcid{0000-0002-6146-4437}\inst{\ref{aff58}}
\and L.~Pizzuti\orcid{0000-0001-5654-7580}\inst{\ref{aff167}}
\and J.~J.~Popp\orcid{0000-0002-3724-1727}\inst{\ref{aff168}}
\and D.~Potter\orcid{0000-0002-0757-5195}\inst{\ref{aff169}}
\and M.~Poulain\orcid{0000-0002-7664-4510}\inst{\ref{aff170}}
\and G.~W.~Pratt\inst{\ref{aff15}}
\and S.~Quai\orcid{0000-0002-0449-8163}\inst{\ref{aff85},\ref{aff14}}
\and M.~Radovich\orcid{0000-0002-3585-866X}\inst{\ref{aff21}}
\and G.~Rodighiero\orcid{0000-0002-9415-2296}\inst{\ref{aff101},\ref{aff21}}
\and W.~Roster\orcid{0000-0002-9149-6528}\inst{\ref{aff59}}
\and S.~Sacquegna\orcid{0000-0002-8433-6630}\inst{\ref{aff141}}
\and M.~Sahl\'en\orcid{0000-0003-0973-4804}\inst{\ref{aff171}}
\and D.~B.~Sanders\orcid{0000-0002-1233-9998}\inst{\ref{aff41}}
\and A.~Schneider\orcid{0000-0001-7055-8104}\inst{\ref{aff169}}
\and D.~Sciotti\orcid{0009-0008-4519-2620}\inst{\ref{aff39},\ref{aff84}}
\and E.~Sellentin\orcid{0009-0002-2655-3458}\inst{\ref{aff172},\ref{aff34}}
\and S.~Serjeant\orcid{0000-0002-0517-7943}\inst{\ref{aff168}}
\and L.~C.~Smith\orcid{0000-0002-3259-2771}\inst{\ref{aff173}}
\and J.~G.~Sorce\orcid{0000-0002-2307-2432}\inst{\ref{aff174},\ref{aff56}}
\and I.~Szapudi\orcid{0000-0003-2274-0301}\inst{\ref{aff41}}
\and M.~Talia\orcid{0000-0003-4352-2063}\inst{\ref{aff85},\ref{aff14}}
\and F.~Tarsitano\orcid{0000-0002-5919-0238}\inst{\ref{aff175},\ref{aff176}}
\and G.~Testera\orcid{0000-0003-2970-766X}\inst{\ref{aff25}}
\and R.~Teyssier\orcid{0000-0001-7689-0933}\inst{\ref{aff177}}
\and S.~Tosi\orcid{0000-0002-7275-9193}\inst{\ref{aff24},\ref{aff13},\ref{aff25}}
\and C.~Uhlemann\orcid{0000-0001-7831-1579}\inst{\ref{aff178}}
\and C.~Valieri\inst{\ref{aff20}}
\and D.~Vergani\orcid{0000-0003-0898-2216}\inst{\ref{aff14}}
\and F.~Vernizzi\orcid{0000-0003-3426-2802}\inst{\ref{aff179}}
\and E.~Vilenius\orcid{0000-0002-6184-7681}\inst{\ref{aff51}}
\and S.~Vinciguerra\orcid{0009-0005-4018-3184}\inst{\ref{aff8}}
\and M.~von~Wietersheim-Kramsta\orcid{0000-0003-4986-5091}\inst{\ref{aff86},\ref{aff150}}
\and N.~A.~Walton\orcid{0000-0003-3983-8778}\inst{\ref{aff173}}
\and L.~Wang\orcid{0000-0002-6736-9158}\inst{\ref{aff180},\ref{aff22}}
\and A.~H.~Wright\orcid{0000-0001-7363-7932}\inst{\ref{aff147}}
\and D.~Scott\orcid{0000-0002-6878-9840}\inst{\ref{aff181}}}
										   
\institute{INAF-IASF Milano, Via Alfonso Corti 12, 20133 Milano, Italy\label{aff1}
\and
Universit\'e Lyon 1, CNRS/IN2P3, IP2I Lyon, Villeurbanne, France\label{aff2}
\and
INAF-Osservatorio Astronomico di Trieste, Via G. B. Tiepolo 11, 34143 Trieste, Italy\label{aff3}
\and
Caltech/IPAC, 1200 E. California Blvd., Pasadena, CA 91125, USA\label{aff4}
\and
Infrared Processing and Analysis Center, California Institute of Technology, Pasadena, CA 91125, USA\label{aff5}
\and
California Institute of Technology, 1200 E California Blvd, Pasadena, CA 91125, USA\label{aff6}
\and
Minnesota Institute for Astrophysics, University of Minnesota, 116 Church St SE, Minneapolis, MN 55455, USA\label{aff7}
\and
Aix-Marseille Universit\'e, CNRS, CNES, LAM, Marseille, France\label{aff8}
\and
University of California, Los Angeles, CA 90095-1562, USA\label{aff9}
\and
Centre de Recherche Astrophysique de Lyon, UMR5574, CNRS, Universit\'e Claude Bernard Lyon 1, ENS de Lyon, 69230, Saint-Genis-Laval, France\label{aff10}
\and
Centre National d'Etudes Spatiales -- Centre spatial de Toulouse, 18 avenue Edouard Belin, 31401 Toulouse Cedex 9, France\label{aff11}
\and
ESAC/ESA, Camino Bajo del Castillo, s/n., Urb. Villafranca del Castillo, 28692 Villanueva de la Ca\~nada, Madrid, Spain\label{aff12}
\and
INAF-Osservatorio Astronomico di Brera, Via Brera 28, 20122 Milano, Italy\label{aff13}
\and
INAF-Osservatorio di Astrofisica e Scienza dello Spazio di Bologna, Via Piero Gobetti 93/3, 40129 Bologna, Italy\label{aff14}
\and
Universit\'e Paris-Saclay, Universit\'e Paris Cit\'e, CEA, CNRS, AIM, 91191, Gif-sur-Yvette, France\label{aff15}
\and
IFPU, Institute for Fundamental Physics of the Universe, via Beirut 2, 34151 Trieste, Italy\label{aff16}
\and
INFN, Sezione di Trieste, Via Valerio 2, 34127 Trieste TS, Italy\label{aff17}
\and
SISSA, International School for Advanced Studies, Via Bonomea 265, 34136 Trieste TS, Italy\label{aff18}
\and
Dipartimento di Fisica e Astronomia, Universit\`a di Bologna, Via Gobetti 93/2, 40129 Bologna, Italy\label{aff19}
\and
INFN-Sezione di Bologna, Viale Berti Pichat 6/2, 40127 Bologna, Italy\label{aff20}
\and
INAF-Osservatorio Astronomico di Padova, Via dell'Osservatorio 5, 35122 Padova, Italy\label{aff21}
\and
Kapteyn Astronomical Institute, University of Groningen, PO Box 800, 9700 AV Groningen, The Netherlands\label{aff22}
\and
ATG Europe BV, Huygensstraat 34, 2201 DK Noordwijk, The Netherlands\label{aff23}
\and
Dipartimento di Fisica, Universit\`a di Genova, Via Dodecaneso 33, 16146, Genova, Italy\label{aff24}
\and
INFN-Sezione di Genova, Via Dodecaneso 33, 16146, Genova, Italy\label{aff25}
\and
Department of Physics "E. Pancini", University Federico II, Via Cinthia 6, 80126, Napoli, Italy\label{aff26}
\and
INAF-Osservatorio Astronomico di Capodimonte, Via Moiariello 16, 80131 Napoli, Italy\label{aff27}
\and
European Southern Observatory, Karl-Schwarzschild-Str.~2, 85748 Garching, Germany\label{aff28}
\and
Instituto de Astrof\'isica e Ci\^encias do Espa\c{c}o, Universidade do Porto, CAUP, Rua das Estrelas, PT4150-762 Porto, Portugal\label{aff29}
\and
Faculdade de Ci\^encias da Universidade do Porto, Rua do Campo de Alegre, 4150-007 Porto, Portugal\label{aff30}
\and
Dipartimento di Fisica, Universit\`a degli Studi di Torino, Via P. Giuria 1, 10125 Torino, Italy\label{aff31}
\and
INFN-Sezione di Torino, Via P. Giuria 1, 10125 Torino, Italy\label{aff32}
\and
INAF-Osservatorio Astrofisico di Torino, Via Osservatorio 20, 10025 Pino Torinese (TO), Italy\label{aff33}
\and
Leiden Observatory, Leiden University, Einsteinweg 55, 2333 CC Leiden, The Netherlands\label{aff34}
\and
Centro de Investigaciones Energ\'eticas, Medioambientales y Tecnol\'ogicas (CIEMAT), Avenida Complutense 40, 28040 Madrid, Spain\label{aff35}
\and
Port d'Informaci\'{o} Cient\'{i}fica, Campus UAB, C. Albareda s/n, 08193 Bellaterra (Barcelona), Spain\label{aff36}
\and
Institute of Space Sciences (ICE, CSIC), Campus UAB, Carrer de Can Magrans, s/n, 08193 Barcelona, Spain\label{aff37}
\and
Institut d'Estudis Espacials de Catalunya (IEEC),  Edifici RDIT, Campus UPC, 08860 Castelldefels, Barcelona, Spain\label{aff38}
\and
INAF-Osservatorio Astronomico di Roma, Via Frascati 33, 00078 Monteporzio Catone, Italy\label{aff39}
\and
INFN -- Sezione di Napoli, Via Cinthia 6, 80126, Napoli, Italy\label{aff40}
\and
Institute for Astronomy, University of Hawaii, 2680 Woodlawn Drive, Honolulu, HI 96822, USA\label{aff41}
\and
Dipartimento di Fisica e Astronomia "Augusto Righi" - Alma Mater Studiorum Universit\`a di Bologna, Viale Berti Pichat 6/2, 40127 Bologna, Italy\label{aff42}
\and
Instituto de Astrof\'{\i}sica de Canarias, E-38205 La Laguna, Tenerife, Spain\label{aff43}
\and
Institute for Astronomy, University of Edinburgh, Royal Observatory, Blackford Hill, Edinburgh EH9 3HJ, UK\label{aff44}
\and
Jodrell Bank Centre for Astrophysics, Department of Physics and Astronomy, University of Manchester, Oxford Road, Manchester M13 9PL, UK\label{aff45}
\and
European Space Agency/ESRIN, Largo Galileo Galilei 1, 00044 Frascati, Roma, Italy\label{aff46}
\and
Institut de Ci\`{e}ncies del Cosmos (ICCUB), Universitat de Barcelona (IEEC-UB), Mart\'{i} i Franqu\`{e}s 1, 08028 Barcelona, Spain\label{aff47}
\and
Instituci\'o Catalana de Recerca i Estudis Avan\c{c}ats (ICREA), Passeig de Llu\'{\i}s Companys 23, 08010 Barcelona, Spain\label{aff48}
\and
Institut de Ciencies de l'Espai (IEEC-CSIC), Campus UAB, Carrer de Can Magrans, s/n Cerdanyola del Vall\'es, 08193 Barcelona, Spain\label{aff49}
\and
Universit\'e Lyon 1, CNRS/IN2P3, IUF, IP2I Lyon, Villeurbanne, France \label{aff50}
\and
Mullard Space Science Laboratory, University College London, Holmbury St Mary, Dorking, Surrey RH5 6NT, UK\label{aff51}
\and
Departamento de F\'isica, Faculdade de Ci\^encias, Universidade de Lisboa, Edif\'icio C8, Campo Grande, PT1749-016 Lisboa, Portugal\label{aff52}
\and
Instituto de Astrof\'isica e Ci\^encias do Espa\c{c}o, Faculdade de Ci\^encias, Universidade de Lisboa, Campo Grande, 1749-016 Lisboa, Portugal\label{aff53}
\and
Space Science Data Center, Italian Space Agency, via del Politecnico snc, 00133 Roma, Italy\label{aff54}
\and
Department of Astronomy, University of Geneva, ch. d'Ecogia 16, 1290 Versoix, Switzerland\label{aff55}
\and
Universit\'e Paris-Saclay, CNRS, Institut d'astrophysique spatiale, 91405, Orsay, France\label{aff56}
\and
Institut universitaire de France (IUF), 1 rue Descartes, 75231 PARIS CEDEX 05, France\label{aff57}
\and
Aix-Marseille Universit\'e, CNRS/IN2P3, CPPM, Marseille, France\label{aff58}
\and
Max Planck Institute for Extraterrestrial Physics, Giessenbachstr. 1, 85748 Garching, Germany\label{aff59}
\and
Universit\"ats-Sternwarte M\"unchen, Fakult\"at f\"ur Physik, Ludwig-Maximilians-Universit\"at M\"unchen, Scheinerstr.~1, 81679 M\"unchen, Germany\label{aff60}
\and
INAF-Istituto di Astrofisica e Planetologia Spaziali, via del Fosso del Cavaliere, 100, 00100 Roma, Italy\label{aff61}
\and
INFN-Bologna, Via Irnerio 46, 40126 Bologna, Italy\label{aff62}
\and
School of Physics, HH Wills Physics Laboratory, University of Bristol, Tyndall Avenue, Bristol, BS8 1TL, UK\label{aff63}
\and
Department of Physics, University of Oxford, Keble Road, Oxford OX1 3RH, UK\label{aff64}
\and
University Observatory, LMU Faculty of Physics, Scheinerstr.~1, 81679 Munich, Germany\label{aff65}
\and
Dipartimento di Fisica "Aldo Pontremoli", Universit\`a degli Studi di Milano, Via Celoria 16, 20133 Milano, Italy\label{aff66}
\and
INFN-Sezione di Milano, Via Celoria 16, 20133 Milano, Italy\label{aff67}
\and
Institute of Theoretical Astrophysics, University of Oslo, P.O. Box 1029 Blindern, 0315 Oslo, Norway\label{aff68}
\and
Jet Propulsion Laboratory, California Institute of Technology, 4800 Oak Grove Drive, Pasadena, CA, 91109, USA\label{aff69}
\and
School of Physics and Astronomy, Lancaster University, Lancaster, LA1 4YB, UK\label{aff70}
\and
Felix Hormuth Engineering, Goethestr. 17, 69181 Leimen, Germany\label{aff71}
\and
Technical University of Denmark, Elektrovej 327, 2800 Kgs. Lyngby, Denmark\label{aff72}
\and
Cosmic Dawn Center (DAWN)\label{aff73}
\and
Max-Planck-Institut f\"ur Astronomie, K\"onigstuhl 17, 69117 Heidelberg, Germany\label{aff74}
\and
NASA Goddard Space Flight Center, Greenbelt, MD 20771, USA\label{aff75}
\and
Universit\'e de Gen\`eve, D\'epartement de Physique Th\'eorique and Centre for Astroparticle Physics, 24 quai Ernest-Ansermet, CH-1211 Gen\`eve 4, Switzerland\label{aff76}
\and
Department of Physics, P.O. Box 64, University of Helsinki, 00014 Helsinki, Finland\label{aff77}
\and
Helsinki Institute of Physics, Gustaf H{\"a}llstr{\"o}min katu 2, University of Helsinki, 00014 Helsinki, Finland\label{aff78}
\and
Laboratoire d'etude de l'Univers et des phenomenes eXtremes, Observatoire de Paris, Universit\'e PSL, Sorbonne Universit\'e, CNRS, 92190 Meudon, France\label{aff79}
\and
SKAO, Jodrell Bank, Lower Withington, Macclesfield SK11 9FT, UK\label{aff80}
\and
Centre de Calcul de l'IN2P3/CNRS, 21 avenue Pierre de Coubertin 69627 Villeurbanne Cedex, France\label{aff81}
\and
University of Applied Sciences and Arts of Northwestern Switzerland, School of Computer Science, 5210 Windisch, Switzerland\label{aff82}
\and
Universit\"at Bonn, Argelander-Institut f\"ur Astronomie, Auf dem H\"ugel 71, 53121 Bonn, Germany\label{aff83}
\and
INFN-Sezione di Roma, Piazzale Aldo Moro, 2 - c/o Dipartimento di Fisica, Edificio G. Marconi, 00185 Roma, Italy\label{aff84}
\and
Dipartimento di Fisica e Astronomia "Augusto Righi" - Alma Mater Studiorum Universit\`a di Bologna, via Piero Gobetti 93/2, 40129 Bologna, Italy\label{aff85}
\and
Department of Physics, Institute for Computational Cosmology, Durham University, South Road, Durham, DH1 3LE, UK\label{aff86}
\and
Universit\'e C\^{o}te d'Azur, Observatoire de la C\^{o}te d'Azur, CNRS, Laboratoire Lagrange, Bd de l'Observatoire, CS 34229, 06304 Nice cedex 4, France\label{aff87}
\and
Niels Bohr Institute, University of Copenhagen, Jagtvej 128, 2200 Copenhagen, Denmark\label{aff88}
\and
Universit\'e Paris Cit\'e, CNRS, Astroparticule et Cosmologie, 75013 Paris, France\label{aff89}
\and
CNRS-UCB International Research Laboratory, Centre Pierre Bin\'etruy, IRL2007, CPB-IN2P3, Berkeley, USA\label{aff90}
\and
Institute of Physics, Laboratory of Astrophysics, Ecole Polytechnique F\'ed\'erale de Lausanne (EPFL), Observatoire de Sauverny, 1290 Versoix, Switzerland\label{aff91}
\and
Dipartimento di Fisica - Sezione di Astronomia, Universit\`a di Trieste, Via Tiepolo 11, 34131 Trieste, Italy\label{aff92}
\and
Telespazio UK S.L. for European Space Agency (ESA), Camino bajo del Castillo, s/n, Urbanizacion Villafranca del Castillo, Villanueva de la Ca\~nada, 28692 Madrid, Spain\label{aff93}
\and
Institut de F\'{i}sica d'Altes Energies (IFAE), The Barcelona Institute of Science and Technology, Campus UAB, 08193 Bellaterra (Barcelona), Spain\label{aff94}
\and
School of Mathematics and Physics, University of Surrey, Guildford, Surrey, GU2 7XH, UK\label{aff95}
\and
European Space Agency/ESTEC, Keplerlaan 1, 2201 AZ Noordwijk, The Netherlands\label{aff96}
\and
Waterloo Centre for Astrophysics, University of Waterloo, Waterloo, Ontario N2L 3G1, Canada\label{aff97}
\and
Department of Physics and Astronomy, University of Waterloo, Waterloo, Ontario N2L 3G1, Canada\label{aff98}
\and
Perimeter Institute for Theoretical Physics, Waterloo, Ontario N2L 2Y5, Canada\label{aff99}
\and
Institute of Space Science, Str. Atomistilor, nr. 409 M\u{a}gurele, Ilfov, 077125, Romania\label{aff100}
\and
Dipartimento di Fisica e Astronomia "G. Galilei", Universit\`a di Padova, Via Marzolo 8, 35131 Padova, Italy\label{aff101}
\and
INFN-Padova, Via Marzolo 8, 35131 Padova, Italy\label{aff102}
\and
Instituto de F\'isica Te\'orica UAM-CSIC, Campus de Cantoblanco, 28049 Madrid, Spain\label{aff103}
\and
Institut de Recherche en Astrophysique et Plan\'etologie (IRAP), Universit\'e de Toulouse, CNRS, UPS, CNES, 14 Av. Edouard Belin, 31400 Toulouse, France\label{aff104}
\and
Universit\'e St Joseph; Faculty of Sciences, Beirut, Lebanon\label{aff105}
\and
Departamento de F\'isica, FCFM, Universidad de Chile, Blanco Encalada 2008, Santiago, Chile\label{aff106}
\and
Universidad Polit\'ecnica de Cartagena member of European University of Technology EUt+, Departamento de Electronica y Tecnolog\'ia de Computadoras, Plaza del Hospital 1, Cartagena, 30202, Spain\label{aff107}
\and
Centre for Information Technology, University of Groningen, P.O. Box 11044, 9700 CA Groningen, The Netherlands\label{aff108}
\and
Astronomisches Rechen-Institut, Zentrum f\"ur Astronomie der Universit\"at Heidelberg, M\"onchhofstr. 12-14, 69120 Heidelberg, Germany\label{aff109}
\and
Dipartimento di Fisica e Scienze della Terra, Universit\`a degli Studi di Ferrara, Via Giuseppe Saragat 1, 44122 Ferrara, Italy\label{aff110}
\and
Istituto Nazionale di Fisica Nucleare, Sezione di Ferrara, Via Giuseppe Saragat 1, 44122 Ferrara, Italy\label{aff111}
\and
ICSC - Centro Nazionale di Ricerca in High Performance Computing, Big Data e Quantum Computing, Via Magnanelli 2, Bologna, Italy\label{aff112}
\and
INAF, Istituto di Radioastronomia, Via Piero Gobetti 101, 40129 Bologna, Italy\label{aff113}
\and
Astronomical Observatory of the Autonomous Region of the Aosta Valley (OAVdA), Loc. Lignan 39, I-11020, Nus (Aosta Valley), Italy\label{aff114}
\and
Department of Mathematical Physics, Institute of Physics, University of S\~ao Paulo, R. do Mat\~ao 1371, 05508-090, S\~ao Paulo, SP, Brazil\label{aff115}
\and
Universidad de La Laguna, Dpto. Astrof\'\i sica, E-38206 La Laguna, Tenerife, Spain\label{aff116}
\and
Universit\"at Innsbruck, Institut f\"ur Astro- und Teilchenphysik, Technikerstr. 25/8, 6020 Innsbruck, Austria\label{aff117}
\and
Oskar Klein Centre for Cosmoparticle Physics, Department of Physics, Stockholm University, Stockholm, SE-106 91, Sweden\label{aff118}
\and
Astrophysics Group, Blackett Laboratory, Imperial College London, London SW7 2AZ, UK\label{aff119}
\and
Univ. Grenoble Alpes, CNRS, Grenoble INP, LPSC-IN2P3, 53, Avenue des Martyrs, 38000 Grenoble, France\label{aff120}
\and
Dipartimento di Fisica, Sapienza Universit\`a di Roma, Piazzale Aldo Moro 2, 00185 Roma, Italy\label{aff121}
\and
Institute of Cosmology and Gravitation, University of Portsmouth, Portsmouth PO1 3FX, UK\label{aff122}
\and
Institut d'Astrophysique de Paris, 98bis Boulevard Arago, 75014, Paris, France\label{aff123}
\and
ICL, Junia, Universit\'e Catholique de Lille, LITL, 59000 Lille, France\label{aff124}
\and
Center for Astrophysics and Cosmology, University of Nova Gorica, Nova Gorica, Slovenia\label{aff125}
\and
Department of Astronomy, Indiana University, 727 East Third Street, Bloomington, IN 47405, USA\label{aff126}
\and
CERCA/ISO, Department of Physics, Case Western Reserve University, 10900 Euclid Avenue, Cleveland, OH 44106, USA\label{aff127}
\and
Laboratoire Univers et Th\'eorie, Observatoire de Paris, Universit\'e PSL, Universit\'e Paris Cit\'e, CNRS, 92190 Meudon, France\label{aff128}
\and
Departamento de F{\'\i}sica Fundamental. Universidad de Salamanca. Plaza de la Merced s/n. 37008 Salamanca, Spain\label{aff129}
\and
Universiteit Gent, Department of Physics and Astronomy, Proeftuinstraat 86 N3, 9000 Ghent, Belgium
\label{aff130}
\and
Konkoly Observatory, HUN-REN CSFK, MTA Centre of Excellence, Budapest, Konkoly Thege Mikl\'os {\'u}t 15-17. H-1121, Hungary\label{aff131}
\and
MTA-CSFK Lend\"ulet Large-Scale Structure Research Group, Konkoly-Thege Mikl\'os \'ut 15-17, H-1121 Budapest, Hungary\label{aff132}
\and
Universit\'e de Strasbourg, CNRS, Observatoire astronomique de Strasbourg, UMR 7550, 67000 Strasbourg, France\label{aff133}
\and
Scuola Superiore Meridionale, Via Mezzocannone 4, 80138, Napoli, Italy\label{aff134}
\and
Department of Physics, Astronomy and Mathematics, University of Hertfordshire, College Lane, Hatfield AL10 9AB, UK\label{aff135}
\and
Instituto de Astrof\'isica e Ci\^encias do Espa\c{c}o, Faculdade de Ci\^encias, Universidade de Lisboa, Tapada da Ajuda, 1349-018 Lisboa, Portugal\label{aff136}
\and
Universidad Polit\'ecnica de Cartagena member of European University of Technology EUt+, Departamento F\'isica Aplicada, Campus Muralla del Mar, Cartagena, 30202, Spain\label{aff137}
\and
Instituto de F\'isica de Cantabria, Edificio Juan Jord\'a, Avenida de los Castros, 39005 Santander, Spain\label{aff138}
\and
Univ. Grenoble Alpes, CNRS, IPAG, 38000 Grenoble, France\label{aff139}
\and
CEA Saclay, DFR/IRFU, Service d'Astrophysique, Bat. 709, 91191 Gif-sur-Yvette, France\label{aff140}
\and
Department of Mathematics and Physics E. De Giorgi, University of Salento, Via per Arnesano, CP-I93, 73100, Lecce, Italy\label{aff141}
\and
INFN, Sezione di Lecce, Via per Arnesano, CP-193, 73100, Lecce, Italy\label{aff142}
\and
INAF-Sezione di Lecce, c/o Dipartimento Matematica e Fisica, Via per Arnesano, 73100, Lecce, Italy\label{aff143}
\and
Dipartimento di Fisica "E. Pancini", Universita degli Studi di Napoli Federico II, Via Cinthia 6, 80126, Napoli, Italy\label{aff144}
\and
INFN Sezione di Napoli, Universita degli Studi di Napoli "Federico II", Compl. Univ. di Monte S. Angelo, Edificio G, Via Cinthia, I-80126, Napoli, Italy\label{aff145}
\and
Department of Computer Science, Aalto University, PO Box 15400, Espoo, FI-00 076, Finland\label{aff146}
\and
Ruhr University Bochum, Faculty of Physics and Astronomy, Astronomical Institute (AIRUB), German Centre for Cosmological Lensing (GCCL), 44780 Bochum, Germany\label{aff147}
\and
DARK, Niels Bohr Institute, University of Copenhagen, Jagtvej 155, 2200 Copenhagen, Denmark\label{aff148}
\and
INAF-Osservatorio Astrofisico di Arcetri, Largo E. Fermi 5, 50125, Firenze, Italy\label{aff149}
\and
Department of Physics, Centre for Extragalactic Astronomy, Durham University, South Road, Durham, DH1 3LE, UK\label{aff150}
\and
Astrophysics Research Centre, University of KwaZulu-Natal, Westville Campus, Durban 4041, South Africa\label{aff151}
\and
School of Mathematics, Statistics \& Computer Science, University of KwaZulu-Natal, Westville Campus, Durban 4041, South Africa\label{aff152}
\and
Department of Physics and Astronomy, Vesilinnantie 5, University of Turku, 20014 Turku, Finland\label{aff153}
\and
Finnish Centre for Astronomy with ESO (FINCA), Quantum, Vesilinnantie 5, University of Turku, 20014 Turku, Finland\label{aff154}
\and
Serco for European Space Agency (ESA), Camino bajo del Castillo, s/n, Urbanizacion Villafranca del Castillo, Villanueva de la Ca\~nada, 28692 Madrid, Spain\label{aff155}
\and
Van Swinderen Institute, University of Groningen, Nijenborgh 3, 9747 AG Groningen, The Netherlands\label{aff156}
\and
Department of Physics and Astronomy, University of the Western Cape, Bellville, Cape Town, 7535, South Africa\label{aff157}
\and
Department of Physics and Helsinki Institute of Physics, Gustaf H\"allstr\"omin katu 2, University of Helsinki, 00014 Helsinki, Finland\label{aff158}
\and
Ohio University, Physics \& Astronomy Department,1 Ohio University, Athens, OH 45701, USA\label{aff159}
\and
Institute for Theoretical Particle Physics and Cosmology (TTK), RWTH Aachen University, 52056 Aachen, Germany\label{aff160}
\and
IRFU, CEA, Universit\'e Paris-Saclay 91191 Gif-sur-Yvette Cedex, France\label{aff161}
\and
Institute for Theoretical Physics, ETH Zurich, Wolfgang-Pauli-Str. 27, 8093 Zurich, Switzerland\label{aff162}
\and
Centro de Astrof\'{\i}sica da Universidade do Porto, Rua das Estrelas, 4150-762 Porto, Portugal\label{aff163}
\and
Dipartimento di Fisica, Universit\`a di Roma Tor Vergata, Via della Ricerca Scientifica 1, Roma, Italy\label{aff164}
\and
INFN, Sezione di Roma 2, Via della Ricerca Scientifica 1, Roma, Italy\label{aff165}
\and
HE Space for European Space Agency (ESA), Camino bajo del Castillo, s/n, Urbanizacion Villafranca del Castillo, Villanueva de la Ca\~nada, 28692 Madrid, Spain\label{aff166}
\and
Dipartimento di Fisica ``G. Occhialini", Universit\`a degli Studi di Milano Bicocca, Piazza della Scienza 3, 20126 Milano, Italy\label{aff167}
\and
School of Physical Sciences, The Open University, Milton Keynes, MK7 6AA, UK\label{aff168}
\and
Department of Astrophysics, University of Zurich, Winterthurerstrasse 190, 8057 Zurich, Switzerland\label{aff169}
\and
Space physics and astronomy research unit, University of Oulu, Pentti Kaiteran katu 1, FI-90014 Oulu, Finland\label{aff170}
\and
Theoretical astrophysics, Department of Physics and Astronomy, Uppsala University, Box 524, 751 20 Uppsala, Sweden\label{aff171}
\and
Mathematical Institute, University of Leiden, Einsteinweg 55, 2333 CA Leiden, The Netherlands\label{aff172}
\and
Institute of Astronomy, University of Cambridge, Madingley Road, Cambridge CB3 0HA, UK\label{aff173}
\and
Univ. Lille, CNRS, Centrale Lille, UMR 9189 CRIStAL, 59000 Lille, France\label{aff174}
\and
Kobayashi-Maskawa Institute for the Origin of Particles and the Universe, Nagoya University, Chikusa-ku, Nagoya, 464-8602, Japan\label{aff175}
\and
Institute for Particle Physics and Astrophysics, Dept. of Physics, ETH Zurich, Wolfgang-Pauli-Strasse 27, 8093 Zurich, Switzerland\label{aff176}
\and
Department of Astrophysical Sciences, Peyton Hall, Princeton University, Princeton, NJ 08544, USA\label{aff177}
\and
Fakult\"at f\"ur Physik, Universit\"at Bielefeld, Postfach 100131, 33501 Bielefeld, Germany\label{aff178}
\and
Institut de Physique Th\'eorique, CEA, CNRS, Universit\'e Paris-Saclay 91191 Gif-sur-Yvette Cedex, France\label{aff179}
\and
SRON Netherlands Institute for Space Research, Landleven 12, 9747 AD, Groningen, The Netherlands\label{aff180}
\and
Department of Physics and Astronomy, University of British Columbia, Vancouver, BC V6T 1Z1, Canada\label{aff181}}    